\documentclass{optica-article}

\journal{opticajournal} %

\articletype{Research Article}

\usepackage{xcolor}
\usepackage{tikz}
\usetikzlibrary{calc, arrows.meta}
\usepackage{pgfplots}
\usepgfplotslibrary{groupplots}
\pgfplotsset{compat=1.18}
\usepackage{pgfplotstable}
\usepackage{standalone}  %
\graphicspath{{./}{figs/}}

\definecolor{umdred}{HTML}{E21833}
\definecolor{umdgold}{HTML}{FFD200}
\definecolor{umddark}{HTML}{15171C}
\definecolor{umdgray}{HTML}{6B6B6B}
\definecolor{umdlight}{HTML}{E6E6E6}
\definecolor{lensfill}{HTML}{EDF1F8}
\definecolor{lensdraw}{HTML}{9AAFCF}
\colorlet{atom}{umdred}  %
\definecolor{pixelblue}{HTML}{2A78D6}
\definecolor{gaussgold}{HTML}{C98F00}  %
\definecolor{subap}{HTML}{FFFFFF}  %
\tikzset{
	lens/.style={fill=lensfill, draw=lensdraw, line width=0.8pt},  %
	laser/.pic={%
		\fill[rounded corners=1.5pt] (-0.5, -0.11) rectangle (-0.08, 0.11);
		\fill (-0.09, -0.05) rectangle (0, 0.05);
	},
	hang from title/.style={baseline={([yshift=-\ht\strutbox-0.3333em]current bounding box.north)}},
}
\pgfplotsset{
	paper/.style={
		font=\small,
		tick label style={font=\small},
		label style={font=\small},
		axis lines*=left,
		axis line style={umdgray},
		tick style={umdgray},
		ymajorgrids,
		grid style={umdlight},
		legend style={font=\small, draw=none, fill=none},
		legend cell align=left,
		every axis plot/.append style={line width=1.2pt},
		table/col sep=comma,
		/pgf/number format/1000 sep={},
	},
	image/.style={
		paper,
		axis lines=box,
		ymajorgrids=false,
		enlargelimits=false,
		axis equal image,
		axis on top,
		tick align=outside,
		major tick length=2pt,
		xtick pos=bottom,  %
		ytick pos=left,
		title style={font=\small, yshift=-2pt, text height=1.6ex, text depth=0.4ex},
		every colorbar/.append style={image colorbar},
	},
	image colorbar/.style={
		unit vector ratio={},  %
		y dir=normal,          %
		width=0.18cm,
		ytick pos=right,
		tick align=outside,
		major tick length=2pt,
		tick label style={font=\small},
		label style={font=\small},
		axis line style={umdgray},
		tick style={umdgray},
		every y tick scale label/.style={
			at={(rel axis cs:0.5,1)}, anchor=south, yshift=3pt, inner sep=0pt,
		},
	},
	pixel/.style={pixelblue},
	gabor/.style={umdred},
	gauss/.style={gaussgold},
	dots/.style={mark=*, mark size=1.8pt, mark options={draw=white, line width=0.6pt}},
}
\DefineJournalWordException{Radio}{Radio}

\begin{document}

\title{Phase-space splatting: Fourier-transform-free Fourier ptychography with Gabor atoms}

\author{Matthew~A.~Chan,\authormark{1,*} Casey~J.~Pellizzari,\authormark{2} and Christopher~A.~Metzler\authormark{1}}
\address{\authormark{1}Department of Computer Science, University of Maryland, College Park, MD 20742\\
\authormark{2}Department of Physics and Meteorology, United States Air Force Academy, Air Force Academy, CO 80840\\}

\email{\authormark{*}mattchan@umd.edu} %

\begin{abstract*} 
Fourier ptychography (FP) is a synthetic aperture imaging technique that recovers high-resolution amplitude and phase images from many low-resolution, intensity-only measurements captured under varied illumination conditions. Today, FP is widely used in digital histopathology and other domains; however, the high computational cost of FP reconstruction has limited its use in real-time applications. To address this challenge, we introduce a novel framework that represents a sample's complex field with a collection of Gabor atoms, rather than pixels.
Critically, because the Fourier transform of a Gabor atom, and its product with Gaussians, is itself a Gabor atom, the FP forward model can be evaluated analytically, without costly fast Fourier transforms (FFTs). As a result, our framework reduces the computational costs of FP reconstruction from $O(HW \log HW)$ to $O(HW)$ for measurements with $HW$ pixels. We demonstrate that at $HW=2048^2$ resolution, this corresponds to a 2.6$\times$ speedup and a 7.5$\times$ reduction in memory usage. 
\end{abstract*}

\section{Introduction}
\label{sec:introduction}

The quantity of information captured by an optical system---referred to as its space-bandwidth product~\cite{goodman1969introduction, lohmann1996space}---is fundamentally defined by the system's resolving power and imaging field-of-view (FOV).
This quantity effectively defines an information trade-off space, where, assuming a constant space-bandwidth product, increasing the numerical aperture (NA) boosts optical resolving power, but at the subsequent cost of reducing the observed FOV~\cite{ou2015high}.
Conversely, expanding the FOV (under the same assumptions) necessarily reduces the effective NA, forcing a compromise between capturing fine spatial detail and imaging large regions.
Synthetic aperture imaging overcomes this trade-off by acquiring multiple low-NA measurements---each capturing distinct frequency information---and computationally constructing a large ``synthetic'' aperture~\cite{pellizzari2017synthetic,holloway2017savi}.
Such techniques have demonstrated long-standing success in the field of radar imaging, where synthetic aperture radar~\cite{soumekh1999synthetic} has been used for tagging unidentified sea vessels~\cite{paolo2022xview3}, mapping earthquake-induced ground displacements~\cite{massonnet1993displacement}, and charting ice flow in the Antarctic~\cite{rignot2011ice}.
More recently, synthetic aperture imaging methods have also begun to show remarkable promise in coherent imaging applications using visible light~\cite{dong2014aperture, wang2022snapshot, chan2026inverse}.
Fourier ptychography (FP) is one such example that has enabled high-resolution, gigapixel imaging of microscopic samples over a wide FOV~\cite{zheng2013wide, konda2020fourier, zheng2021concept}.

\begin{figure}[t]
	\centering
	\small
	\tikzset{every picture/.append style={hang from title}}
	\setlength{\tabcolsep}{4pt}
	\sbox0{%
		\begin{tabular}{|l@{\hspace{0.8em}}l|}
			\hline
			\multicolumn{2}{|l|}{\textbf{FFT-free reconstruction}} \\
			\hline
			Run time: & {$O(HW)$} \\
			Memory: & {$O(HW)$} \\
			\hline
			\multicolumn{2}{|l|}{\textbf{FFT-based reconstruction}} \\
			\hline
			Run time: & $O(HW \log HW)$ \\
			Memory: & $O(s^2HW)$ \\[3pt]
			\hline
		\end{tabular}}%
	\pgfmathsetmacro{\gabsampleH}{(\ht0 + \dp0) / 1cm}%
	\setbox2=\hbox{\linewidth=0.64\textwidth \input{figs/tikz/gabor_sample.tex}}%
	\setbox4=\hbox{\input{figs/gabor_lattice.tex}}%
	\setbox6=\hbox{\linewidth=0.33\textwidth \ifdefined\gabsampleH \let\h\gabsampleH \else \def\h{4}\fi
\pgfmathheight{"(a)"}
\pgfmathsetmacro{\hl}{\pgfmathresult/28.4528}  %
\pgfmathsetmacro{\hh}{\hl + (\dp\strutbox + 0.3333em + 0.1cm)/1cm + \h}
\begin{tikzpicture}[
	x=1cm, y=\hh cm / 4,  %
	base/.style={umdlight, line width=0.6pt},
	op/.style={font=\large, text=umddark},
	name/.style={anchor=mid east, font=\small, inner sep=0pt},
	]
	\pgfmathwidth{"Gabor atom"}
	\pgfmathsetmacro{\nw}{\pgfmathresult/28.4528 + 0.2}  %
	\pgfmathsetmacro{\W}{(\linewidth/1cm - \nw)/2}
	\pgfmathsetmacro{\c}{\nw + \W}
	\pgfmathsetmacro{\s}{0.2*\W}             %
	\pgfmathsetmacro{\k}{40/\W}              %
	\colorlet{atom}{umdred}

	\pgfmathsetmacro{\pad}{(\ht\strutbox + 0.3333em)/1cm - \hl}
	\path (\c, 0) ++(0, \pad cm);

	\begin{scope}[shift={(\c, 0)}]
		\draw[base] (-\W, -0.7) -- (\W, -0.7);
		\draw[umddark, line width=1.4pt, domain=-\W:\W, samples=120]
			plot (\x, {-0.7 + 0.7*exp(-\x*\x/(2*\s*\s))});

		\node[op] at (0, -1.125) {$\times$};

		\draw[base] (-\W, -1.85) -- (\W, -1.85);
		\draw[umdgray!70, line width=1.2pt, domain=-\W:\W, samples=500]
			plot (\x, {-1.85 + 0.3*cos(\k*\x r)});

		\node[op] at (0, -2.575) {$=$};

		\draw[base] (-\W, -3.5) -- (\W, -3.5);
		\draw[atom!55, dashed, line width=0.6pt, domain=-3*\s:3*\s, samples=80]
			plot (\x, {-3.5 + 0.5*exp(-\x*\x/(2*\s*\s))});
		\draw[atom!55, dashed, line width=0.6pt, domain=-3*\s:3*\s, samples=80]
			plot (\x, {-3.5 - 0.5*exp(-\x*\x/(2*\s*\s))});
		\draw[atom, line width=1.4pt, domain=-\W:\W, samples=500]
			plot (\x, {-3.5 + 0.5*exp(-\x*\x/(2*\s*\s))*cos(\k*\x r)});

		\node[name] at (-\W - 0.2, -0.35) {Gaussian};
		\node[name] at (-\W - 0.2, -1.85) {Wave};
		\node[name] at (-\W - 0.2, -3.5) {Gabor atom};
	\end{scope}
\end{tikzpicture}%
}%
	\noindent(a)\hspace{0.5em}\usebox6\hfill\usebox2
	\par\medskip
	\noindent\tikz[baseline=0pt]{
		\useasboundingbox (0,0) -- (\textwidth,0);
		\draw[umdgray, dotted, line width=0.6pt] (0,0) -- (\textwidth,0);
	}
	\par\medskip
	\dimen4=\dimexpr \dp\strutbox + 0.3333em + (\ht0 + \dp0) * 21 / 1160 \relax
	\noindent\rlap{\raisebox{0.8em}{(b)}}\hfill\usebox4\hfill
	\begin{minipage}[t]{\wd0}
		\centering
		Reconstruction cost\vrule depth \dimen4 width 0pt\par\nointerlineskip
		\usebox0
	\end{minipage}\hfill\null
	\caption{\textbf{Gabor atom representation.}
		(a) Gabor atoms (i.e., Gaussians modulated with pure carrier frequencies) are used to parameterize a complex sample field.
		(b) Every atom has a 4D space-frequency position in $(x, y, f_x, f_y)$ space, which is sampled from a fixed 4D grid (depicted as \textcolor{umdred}{$\boldsymbol{\times}$}'s on two 2D grids).
		The number of sampled $(x,y)$ coordinates grows linearly with the sensor's FOV (shown with expanding arrows). 
		The number of sampled $(f_x, f_y)$ coordinates is constant, set to span the synthetic aperture band (sub-apertures are depicted as white circles).
		Gabor atoms permit \emph{FFT-free} reconstruction with costs that scale linearly with the number of sensor pixels $HW$, reducing run times by $O(\log HW)$ and memory by an $O(s^2)$ upsampling factor.
	}
	\label{fig:overview}
\end{figure}

Despite its potential, FP's broader adoption remains limited by its slow, memory-intensive reconstruction process~\cite{kellman2020memory, yeh2015experimental, konda2020fourier, tian2015computational}. 
During optimization, each iteration requires an expensive numerical evaluation of the forward optical propagation model, which is repeated for every acquisition (typically hundreds~\cite{tian2014multiplexed}) and every measured wavelength (three or more for color reconstructions~\cite{zhang2022hyperspectral,chan2024sparse}).
The bulk of the computation involved in the evaluation of the forward model is contributed by forward and inverse fast Fourier transform (FFT) operations, 
which incur a run time cost that scales prohibitively with the measurement resolution.
Recent works have sought to alleviate some of these computational burdens by leveraging modern advances in machine learning~\cite{jiang2018solving, nguyen2018deep}.
Zhou \emph{et al.}~\cite{zhou2023fourier} used a coordinate-based neural network~\cite{mildenhall2020nerf, tancik2020fourier, sitzmann2020implicit}, which can be queried ad hoc to obtain the sample's amplitude and phase at arbitrary spatial locations, to compactly represent the sample.
Their compressed, latent-space representation significantly reduces the memory footprint necessary to store the reconstructed sample when compared to prior dense pixel representations.
More recently, Zhao~\emph{et al.}~\cite{zhao2026gaussian} represented both the complex sample and the pupil with anisotropic 2D Gaussians, similarly reducing storage costs while also improving robustness to sparse sampling and aberrations.
However, all of these methods share a common bottleneck: regardless of the underlying representation used, the sample must be rasterized onto a dense pixel grid for FFT-based propagation, incurring computational costs that scale $O(HW \log HW)$ with the number of sensor pixels $HW$.

In this work, we directly address the demanding run time and memory budgets required by current FP reconstruction algorithms and, in doing so, identify the aforementioned pixel rasterization step as a key limiting factor.
Pixels, in particular, are inefficient for optical propagation because they are necessarily local in space and global in frequency~\cite{horstmeyer2014phase} (i.e., the FFT of a pixel in space yields oscillations which are global in frequency).
In contrast, efficient representations should have locality in both domains to enable fast computation of the forward model---a process which typically involves operations which are local in space (e.g., simulating photon shot noise~\cite{monakhova2022dancing}) and in frequency (e.g., modeling aberrations in the pupil plane~\cite{ou2014embedded}).
Motivated by this observation, we propose a novel parameterization in which the sample's complex field is represented by a series of Gabor atoms~\cite{gabor1946theory}---elements which have locality in space and frequency (see Fig.~\ref{fig:overview}).
Crucially, this parameterization permits a closed-form, \emph{FFT-free} forward model, which circumvents the prior need to render dense pixel grids for propagation.
We refer to our approach as \emph{phase-space splatting} since each atom occupies a localized region of optical phase-space~\cite{zhang2009wigner, bastiaans1979wigner} (i.e., the joint space-frequency domain).
Formal definitions for Gabor atoms, as well as our Gabor parameterization of the sample, are provided in Sec.~\ref{sec:representing_complex_fields_with_gabor_atoms}.
In the following section (Sec.~\ref{sec:optical_propagation_with_gabor_atoms}), we derive an analytical closed-form forward model for the Gabor frame~\cite{daubechies1986painless}, which crucially does not require the FFT.
We further expand upon this model in Sec.~\ref{sec:modeling_aberrations} to handle quadratic phase aberrations like defocus.
Initial experiments in Sec.~\ref{sec:experiments} demonstrate reduced run time and memory costs on simulated measurements of increasing resolution using the proposed approach.
Further validation is conducted on real FP measurements in Sec.~\ref{sec:reconstructing_real_fpm_data} to verify the accuracy of our aberration-aware model.
Lastly, limitations of our method and discussions relating our work to Gaussian splatting~\cite{kerbl2023gaussian} are provided in Secs.~\ref{sec:limitations} and~\ref{sec:discussion}, respectively.

\section{Methods}
\label{sec:methods}

\subsection{Representing complex optical fields with Gabor atoms}
\label{sec:representing_complex_fields_with_gabor_atoms}

Gabor atoms are characterized by a Gaussian function---defined in space---which also carries a frequency component.
A complex Gabor atom is formally described as a function
\begin{equation}
	g(\mathbf{x}) = A \exp\left(-\frac{\|\mathbf{x}-\mathbf{p}\|^2}{2\sigma_x^2}\right) \exp(i 2 \pi \boldsymbol{\nu}^T \mathbf{x}),
	\label{eq:gabor_definition}
\end{equation}
defined for two-dimensional spatial coordinates $\mathbf{x} = [x, y]^T \in \mathbb{R}^2$ with complex amplitude $A \in \mathbb{C}$, isotropic variance $\sigma_x^2$, and position $\mathbf{p}$ in space and $\boldsymbol{\nu}$ in frequency~\cite{gabor1946theory}.
Each atom essentially characterizes a localized bundle of light rays~\cite{galdi2001narrow} with spatial position $\mathbf{p}$ and propagation direction $\boldsymbol{\nu}$, such that propagation through an optical system reduces to a sequence of linear transformations on each atom~\cite{bastiaans1998gabor} (see Supplement 1).
We therefore choose to represent the complex field of a sample measured by an FP system using a superposition of a set of $N$ Gabor atoms
\begin{equation}
	\tilde{u}(\mathbf{x}) = \sum_{j=1}^{N} g_j(\mathbf{x}).
	\label{eq:gabor_frame}
\end{equation}
We define the atoms' locations $(\mathbf{p}, \boldsymbol{\nu})$ on a fixed 4D lattice---illustrated in Fig.~\ref{fig:overview}(b)---and also assign them a fixed spatial footprint of variance $\sigma_x^2$, for reasons discussed in Sec.~\ref{sec:benchmarking_run_time_and_memory}.
The only freely optimized parameter is therefore the complex amplitude $A$.

\subsection{FFT-free forward model with Gabor atoms}
\label{sec:optical_propagation_with_gabor_atoms}

Image plane intensity measurements captured by an FP system~\cite{zheng2013wide, goodman1969introduction} are described by
\begin{equation}
	I(\mathbf{x}) = \left| \mathcal{F}^{-1}\left\{ \mathcal{F}\left\{ u(\mathbf{x}) \exp(i 2 \pi \mathbf{t}^T \mathbf{x}) \right\} P(\mathbf{f}) \right\} \right|^2,
	\label{eq:forward_model}
\end{equation}
where $\mathcal{F}$ denotes the Fourier transform, $P$ is the pupil function, $\mathbf{f} = [f_x, f_y]^T \in \mathbb{R}^2$ are spatial frequency coordinates, and $\mathbf{t} = \sin\boldsymbol{\theta}/\lambda$ is the spatial frequency associated with a \emph{tilted} illumination source of angle $\boldsymbol{\theta}$ and wavelength $\lambda$.
Assume, for now, that the pupil is characterized by a circular aperture function
\begin{equation}
	\text{circ}(r) = \begin{cases}
		1, \quad r \leq 1 \\
		0, \quad \text{otherwise}
	\end{cases}
\end{equation}
with a finite support defined by its cutoff frequency $f_\text{c} = \mathrm{NA}_\text{obj}/\lambda$, where $\mathrm{NA}_\text{obj}$ is the numerical aperture of the objective, such that
\begin{equation}
	P(\mathbf{f}) = \text{circ}\left(\frac{\lambda \| \mathbf{f} \|}{\mathrm{NA}_\text{obj}}\right).
	\label{eq:pupil_function}
\end{equation}

As previously outlined in Sec.~\ref{sec:introduction}, the majority of the cost involved in computing Eq.~\eqref{eq:forward_model} is driven by forward and inverse FFT operations.
One key property of Gabor atoms, which motivates their use here, is that their Fourier transform has a closed-form analytical solution~\cite{bastiaans1998gabor}---that is, it produces \emph{yet another Gabor atom} with variance $\sigma_f^2$ in the frequency domain, expressed as
\begin{equation}
	\mathcal{F}\{g\}(\mathbf{f}) = \frac{A}{2 \pi \sigma_f^2} \exp\left(-\frac{\|\mathbf{f}-\boldsymbol{\nu}\|^2}{2\sigma_f^2}\right) \exp(-i 2 \pi \mathbf{p}^T (\mathbf{f}-\boldsymbol{\nu})).
	\label{eq:closed_form_fft}
\end{equation}
Importantly, all operations required by the FP forward model described by Eq.~\eqref{eq:forward_model} (e.g., Fourier transforms, multiplying by a phase ramp, applying a pupil stop) preserve each atom's expressibility in closed form.
To illustrate this, let us substitute the sample $u(\mathbf{x})$ with our Gabor approximation $\tilde{u}(\mathbf{x})$ and walk through the propagation process.
First, the phase ramp caused by off-axis illumination results in a linear shift of each atom's frequency term, yielding $\boldsymbol{\nu}^\prime = \boldsymbol{\nu} + \mathbf{t}$.
Subsequent propagation through the objective lens results in a Fourier transform of the sample's field, which is applied in closed form to each atom using Eq.~\eqref{eq:closed_form_fft}.
The pupil function described in Eq.~\eqref{eq:pupil_function} then applies a bandpass filter to the sample's angular spectrum, which is achieved by masking out all atoms satisfying $\| \boldsymbol{\nu}^\prime_j \| > f_\text{c}$.
Finally, the inverse Fourier transform is applied to the masked atoms---again using (the inverse of) Eq.~\eqref{eq:closed_form_fft}---to obtain the image plane intensity measurement in closed form
\begin{equation}
	\tilde{I}(\mathbf{x}) =\left| \sum_{j \in \mathcal{S}} A_{j} \exp\left(-\frac{\|\mathbf{x}-\mathbf{p}_{j}\|^2}{2\sigma_x^2}\right) \exp(i 2 \pi \boldsymbol{\nu}_{j}^{\prime T} \mathbf{x}) \right|^2,
	\label{eq:closed_form_measurement}
\end{equation}
where $\mathcal{S} = \{ j \in \{1, \dots, N\} : \| \boldsymbol{\nu}_j^\prime \| \leq f_\text{c} \}$ is the set of indices of the atoms passed by the pupil.
Note that, much like Gaussians, the sum of Gabor atoms does not produce a Gabor atom.
Each individual atom in Eq.~\eqref{eq:closed_form_measurement} is therefore computed in closed form, after which subsequent sum and squared intensity operations are computed on a discrete $HW$-resolution grid.

\subsection{Modeling aberrations}
\label{sec:modeling_aberrations}

The pupil function described by Eq.~\eqref{eq:pupil_function} is na{\"i}ve in that it implicitly assumes the measurements are free of optical aberrations; in practice, however, this is almost never the case~\cite{bianco2020miscalibration, eckert2018efficient}.
To mitigate model mismatch, aberrations should therefore be measured prior to reconstruction (e.g., through pre-calibration processes) and subsequently incorporated into the forward model during optimization.
We extend our prior model of the pupil function in Eq.~\eqref{eq:pupil_function} to additionally represent quadratic phase aberrations, expressed as
\begin{equation}
	P(\mathbf{f}) = \text{circ}\left(\frac{\lambda\|\mathbf{f}\|}{\mathrm{NA}_\text{obj}}\right) \exp\left(i\frac{d\lambda^2\|\mathbf{f}\|^2}{\mathrm{NA}_\text{obj}^2}\right),
	\label{eq:defocus_pupil}
\end{equation}
where, in free space, the defocus term $d \in \mathbb{R}$ relates to defocus distance $\Delta z$ through $d = -\pi \Delta z \mathrm{NA}_\text{obj}^2 / \lambda$.
To incorporate Eq.~\eqref{eq:defocus_pupil} into our closed-form forward model, we leverage another key property of Gabor atoms---that is, \emph{Gabor atoms remain Gabor atoms under multiplication with Gaussians}~\cite{bastiaans1998gabor}.
More formally, Gabor atoms are closed under multiplication with any function from the family of complex-valued isotropic Gaussian functions, defined as
\begin{equation}
	\mathcal{G} = \left\{ \exp\left(-\frac{1}{2} a \|\mathbf{x}\|^2 + \mathbf{b}^T\mathbf{x} + c\right) : a \in \mathbb{C}, \mathbf{b} \in \mathbb{C}^2, c \in \mathbb{C}\right\},
	\label{eq:gaussian_family}
\end{equation}
for $\mathfrak{Re}(a) \geq 0$.
We opt to explicitly parameterize the aberrated pupil model in Eq.~\eqref{eq:defocus_pupil} using a single Gaussian, which produces closed-form \emph{aberrated} intensity measurements,
\begin{equation}
	\tilde{I}(\mathbf{x}) =\left| \sum_{j \in \mathcal{S}} A_{j}^\prime \exp\left(-\frac{\|\mathbf{x}-\mathbf{p}_{j}^\prime \|^2}{2\sigma_x^{\prime 2}}\right) \exp(i 2 \pi \boldsymbol{\nu}_{j}^{\prime T} \mathbf{x}) \right|^2
	\label{eq:closed_form_defocus_measurement}
\end{equation}
with modified amplitudes, variances, and positions, given respectively by
\begin{equation}
	A^\prime = \frac{A \sigma_x^2}{\sigma_x^{\prime 2}} \exp\left( i \frac{d\lambda^2\|\boldsymbol{\nu}^\prime\|^2}{\mathrm{NA}_\text{obj}^2} \right), \quad
	\sigma^{\prime 2}_x = \sigma_x^2 - i\frac{d\lambda^2}{2 \pi^2 \mathrm{NA}_\text{obj}^2}, \quad
	\mathbf{p}^\prime = \mathbf{p} - \frac{d\lambda^2}{\pi \mathrm{NA}_\text{obj}^2}\boldsymbol{\nu}^\prime.
\end{equation}

\section{Experiments}
\label{sec:experiments}

\subsection{Benchmarking run time and memory scaling}
\label{sec:benchmarking_run_time_and_memory}

To evaluate the performance of our method across resolution scales, we numerically simulate an optical system with an expanding FOV, which is optically equivalent to acquiring measurements on sensors with increasingly large physical extents (for fixed pixel pitch).
The ground-truth sample is formed by taking an image of a United States Air Force (USAF) resolution target, with a predefined fixed physical size of 20\,cm$\times$20\,cm, and tiling it vertically and horizontally to effectively expand the FOV, producing measurements of $HW \in \{128^2, 256^2, 512^2, 1024^2, 2048^2\}$ pixels.
The upper resolution limit $HW=2048^2$ was determined by the 48\,GB of VRAM available to the NVIDIA RTX A6000 used in our experiments.
Optimization at higher resolutions using the pixel baseline exceeded our hardware memory budget, due to large gradient updates of size $M(s\sqrt{HW})^2$, which already reach $M(4\cdot2048)^2$ at $HW=2048^2$.
Optical parameters other than the sensor resolution (e.g., pupil function, illumination angles, pixel pitch, etc.) are fixed across tested resolutions in order to maintain consistent sample feature sizes as $HW$ grows.
 
\paragraph{Optics.}

The simulated optical system is configured to model a macroscopic, transmission-mode FP setup~\cite{dong2014aperture} with illumination wavelength $\lambda = 500$\,nm, propagation distance $z = 80$\,m, aperture radius $7.5$\,mm, and pixel pitch $\Delta x = 781$\,$\upmu$m.
The aperture is uniformly scanned across a $9\times 9$ grid spanning $\pm 22.5$\,mm such that neighboring pupils have $62.5\%$ overlap~\cite{bunk2008influence}, yielding $M=81$ measurements.
Each measurement is defined on a \emph{low-resolution} (LR) grid of $HW$ pixels with pixel pitch $\Delta x$.
In contrast, we reconstruct the sample field on an $s=4$ times upsampled \emph{high-resolution} (HR) grid composed of $16HW$ pixels with pixel pitch $\Delta x/4$.
This upsampled grid is necessary to properly resolve fine details in the super-resolved image because the computationally constructed large synthetic aperture extends beyond frequencies supported by the LR grid. 
We specifically choose a $4\times$ upsampling rate in this experiment to mirror the theoretically achievable super-resolution factor, which is defined by the ratio between the NA of the synthetic aperture and that of the objective lens~\cite{ou2015high},
\begin{equation}
  \frac{\mathrm{NA}_\text{obj} + \mathrm{NA}_\text{illum}}{\mathrm{NA}_\text{obj}}
  = \frac{(7.5\,\text{mm} + 22.5\,\text{mm})/z}{7.5\,\text{mm}/z} = 4,
\end{equation}
where $\mathrm{NA}_\text{illum}$ denotes the maximum NA of the tilted illumination.

\begin{figure}[t]
	\centering
	\pgfplotstableread[col sep=comma]{figs/data/benchmark.csv}\benchtable
\pgfplotstablegetrowsof{\benchtable}
\pgfmathtruncatemacro{\benchlast}{\pgfplotsretval - 1}
\foreach \col in {n, time_mean_px, time_mean_gabor, mem_mean_px, mem_mean_gabor} {
	\pgfplotstablegetelem{\benchlast}{\col}\of\benchtable
	\expandafter\xdef\csname bench@\col\endcsname{\pgfplotsretval}
}
\def\benchend#1{\csname bench@#1\endcsname}
\begin{tikzpicture}[end/.style={anchor=south east, inner sep=2pt, xshift=-3pt, yshift=1pt}]
	\begin{groupplot}[
		paper,
		group style={group size=2 by 1, horizontal sep=2.3cm},  %
		width=0.46\textwidth, height=4.6cm,
		xmode=log, log basis x=2,
		xtick=data,
		xticklabel={$\pgfmathparse{int(round(2^\tick))}\pgfmathprintnumber{\pgfmathresult}^2$},
		xlabel={\# of pixels},
		ymin=0,
		enlarge x limits=0.06,
		clip=false,
		]
		\nextgroupplot[title={{Run time per iteration}\strut}, ylabel={ms}, legend pos=north west]
		\addplot[pixel, dots] table[x=n, y=time_mean_px] {\benchtable};
		\addlegendentry{Pixel}
		\addplot[gabor, dots] table[x=n, y=time_mean_gabor] {\benchtable};
		\addlegendentry{Gabor}
		\node[end, text=pixelblue] at (axis cs:\benchend{n},\benchend{time_mean_px})
			{\pgfmathprintnumber[fixed, precision=0]{\benchend{time_mean_px}}\,ms};
		\node[end, anchor=west, xshift=3pt, yshift=0pt, text=umdred]
			at (axis cs:\benchend{n},\benchend{time_mean_gabor})
			{\pgfmathprintnumber[fixed, precision=0]{\benchend{time_mean_gabor}}\,ms};

		\nextgroupplot[title={{Peak memory}\strut}, ylabel={GiB}]
		\addplot[pixel, dots] table[x=n, y=mem_mean_px] {\benchtable};
		\addplot[gabor, dots] table[x=n, y=mem_mean_gabor] {\benchtable};
		\node[end, text=pixelblue] at (axis cs:\benchend{n},\benchend{mem_mean_px})
			{\pgfmathprintnumber[fixed, precision=2]{\benchend{mem_mean_px}}\,GiB};
		\node[end, anchor=south, xshift=0pt, yshift=2pt, text=umdred]
			at (axis cs:\benchend{n},\benchend{mem_mean_gabor})
			{\pgfmathprintnumber[fixed, precision=2]{\benchend{mem_mean_gabor}}\,GiB};
	\end{groupplot}
\end{tikzpicture}%
	\caption{\textbf{Computational complexity scaling with the number of pixels.}
		Using the closed-form Gabor propagation model accelerates FP reconstruction times and reduces memory costs across all simulated sensor resolutions compared to traditional methods.
	}
	\label{fig:complexity_scaling}
\end{figure}
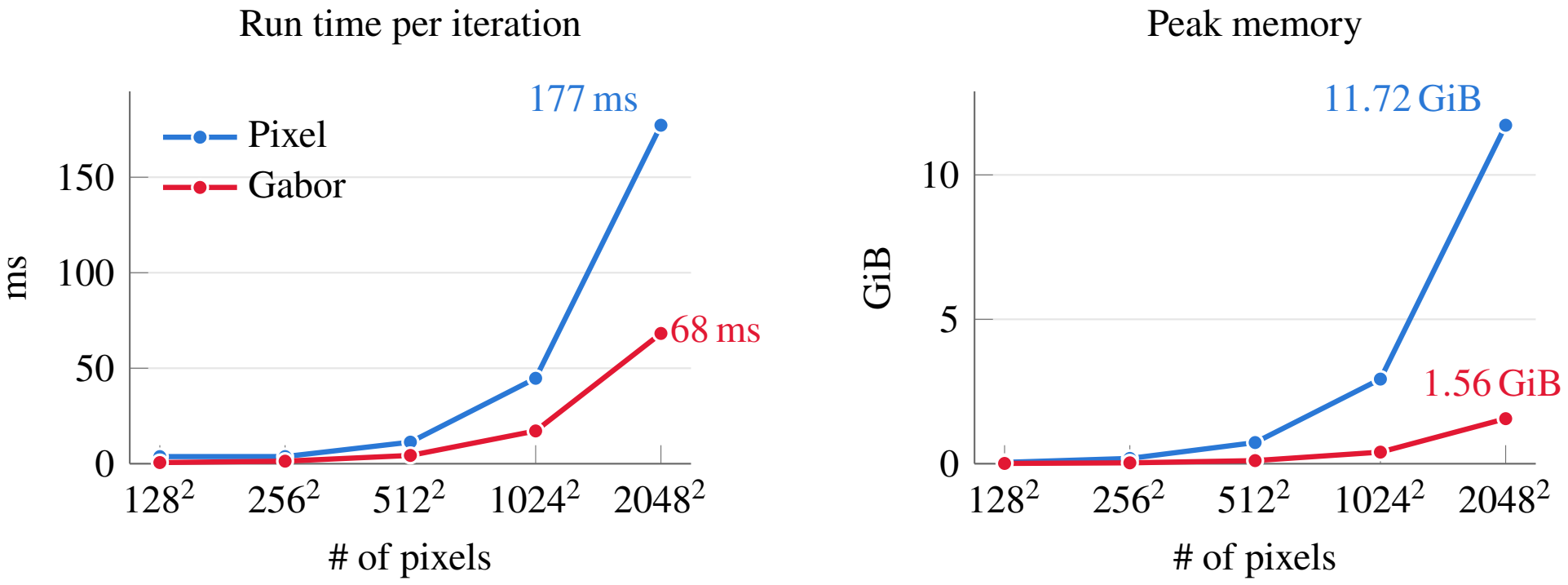

\paragraph{Baselines.}

We benchmark the proposed Gabor reconstruction method primarily against a traditional pixel-based reconstruction method, which directly optimizes the HR sample spectrum $U(\mathbf{f})$.
Note that, while specific implementation details and representations (e.g., Gaussians~\cite{zhao2026gaussian}, implicit neural representations~\cite{zhou2023fourier}) used by state-of-the-art FP methods vary, they all fundamentally rely on FFTs for reconstruction and therefore experience similar asymptotic costs.
Specifically, their run time complexity is bounded by the $O(HW \log HW)$ cost associated with computing the FFT.
Memory complexity is instead bounded by large $O(s^2 HW)$ gradient updates to the dense HR grid.

\begin{figure}[t]
	\small
	\tikzset{every picture/.append style={hang from title}}
	\noindent\rlap{(a)}\input{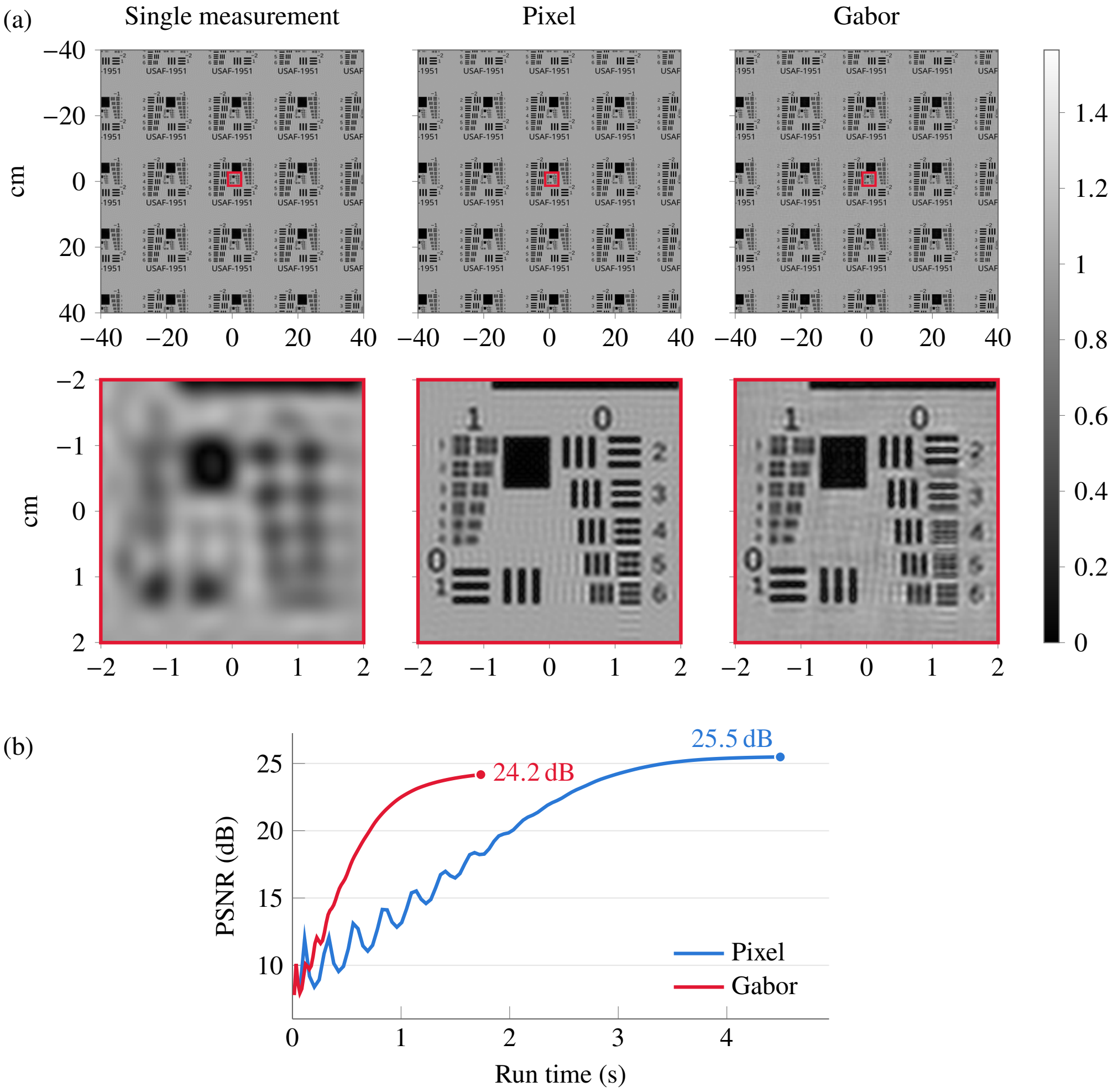}%
\pgfmathsetmacro{\reczoomhx}{(\reczoomxmax - \reczoomxmin) / 2}%
\pgfmathsetmacro{\reczoomhy}{(\reczoomymax - \reczoomymin) / 2}%
\def\recfull#1#2{%
	\nextgroupplot[#2,
		xmin=\recxmin, xmax=\recxmax, ymin=\recymin, ymax=\recymax,
		xtick={-40,-20,...,40}, ytick={-40,-20,...,40}]  %
	\addplot graphics[xmin=\recxmin, xmax=\recxmax, ymin=\recymax, ymax=\recymin]
		{figs/data/rec_#1.png};
	\draw[umdred, line width=0.8pt]
		(axis cs:\reczoomxmin,\reczoomymin) rectangle (axis cs:\reczoomxmax,\reczoomymax);
}%
\def\reczoom#1#2{%
	\nextgroupplot[#2,
		xmin=-\reczoomhx, xmax=\reczoomhx, ymin=-\reczoomhy, ymax=\reczoomhy,
		xtick={-2,...,2}, ytick={-2,...,2},
		axis line style={umdred, line width=1.2pt}]
	\addplot graphics[xmin=-\reczoomhx, xmax=\reczoomhx, ymin=\reczoomhy, ymax=-\reczoomhy]
		{figs/data/rec_#1_zoom.png};
}%
\pgfmathsetlengthmacro{\recw}{(\textwidth - 74pt - 2*0.65cm) / 3}%
\begin{tikzpicture}
	\begin{groupplot}[
		image,
		group style={group size=3 by 2, horizontal sep=0.65cm, vertical sep=0.8cm},
		scale only axis, width=\recw, height=\recw,
		y dir=reverse,  %
		colormap/blackwhite,
		point meta min=\recvmin, point meta max=\recvmax,
		]
		\recfull{single}{title={Single measurement}, ylabel={cm}}
		\recfull{pixel}{title={Pixel}, yticklabels={}}
		\recfull{gabor}{title={Gabor}, yticklabels={}}
		\reczoom{single}{ylabel={cm}}
		\reczoom{pixel}{yticklabels={}}
		\reczoom{gabor}{yticklabels={}}
	\end{groupplot}
	\pgfpointdiff{\pgfpointanchor{group c3r2}{south east}}{\pgfpointanchor{group c3r1}{north east}}
	\pgfgetlastxy{\recdx}{\recbarh}
	\pgfplotscolorbardrawstandalone[
		colormap/blackwhite,
		point meta min=\recvmin, point meta max=\recvmax,
		colorbar style={
			image colorbar,
			at={($(group c3r1.north east) + (0.25cm, 0)$)}, anchor=north west,
			height=\recbarh,
		},
	]
\end{tikzpicture}%
	\par\bigskip
	\noindent\rlap{(b)}\hfill\pgfplotstableread[col sep=comma]{figs/data/psnr_vs_time.csv}\psnrtable
\pgfplotstablegetrowsof{\psnrtable}%
\pgfmathtruncatemacro{\psnrlast}{\pgfplotsretval - 1}%
\foreach \col in {time_px, psnr_px, time_gabor, psnr_gabor} {%
	\pgfplotstablegetelem{\psnrlast}{\col}\of\psnrtable
	\expandafter\xdef\csname psnr@\col\endcsname{\pgfplotsretval}%
}%
\def\psnrend#1{\csname psnr@#1\endcsname}%
\begin{tikzpicture}[
	end/.style={anchor=south east, inner sep=2pt, yshift=1pt},
	trim axis left, trim axis right,
	]
	\begin{axis}[
		paper,
		width=0.6\textwidth, height=5cm,
		xlabel={Run time (s)},
		ylabel={PSNR (dB)},
		xmin=0,
		clip=false,
		legend pos=south east,
		]
		\addplot[pixel] table[x=time_px, y=psnr_px] {\psnrtable};
		\addlegendentry{Pixel}
		\addplot[gabor] table[x=time_gabor, y=psnr_gabor] {\psnrtable};
		\addlegendentry{Gabor}
		\addplot[pixel, dots, forget plot] coordinates {(\psnrend{time_px},\psnrend{psnr_px})};
		\addplot[gabor, dots, forget plot] coordinates {(\psnrend{time_gabor},\psnrend{psnr_gabor})};
		\node[end, text=pixelblue] at (axis cs:\psnrend{time_px},\psnrend{psnr_px})
			{\pgfmathprintnumber[fixed, zerofill, precision=1]{\psnrend{psnr_px}}\,dB};
		\node[end, anchor=west, xshift=2pt, yshift=0pt, text=umdred]
			at (axis cs:\psnrend{time_gabor},\psnrend{psnr_gabor})
			{\pgfmathprintnumber[fixed, zerofill, precision=1]{\psnrend{psnr_gabor}}\,dB};
	\end{axis}
\end{tikzpicture}%
\hfill\null
	\caption{\textbf{Simulated USAF target.}
		(a) Reconstruction using Gabor atoms super-resolves a simulated resolution target with quality similar to traditional methods (e.g., both methods resolve up to Group 0 Element 6).
		Minor artifacts in the Gabor reconstruction are caused by approximation errors in the analytical forward model.
		(b) The Gabor method converges to its PSNR ceiling faster than the pixel baseline.
	}
	\label{fig:rec_result}
	\label{fig:psnr_vs_time}
\end{figure}

In our implementation of Eq.~\eqref{eq:gabor_frame}, we define fixed atom positions on a 2D grid in both the spatial and the frequency domains---as shown in Fig.~\ref{fig:overview}(b)---and initialize one atom for every 4D space-frequency coordinate pair $(x, y, f_x, f_y)$.
The 2D spatial grid is constructed by uniformly subdividing the sample's FOV into $L_x^2$ discrete locations, spaced $\Delta L_x = 64$ LR pixels apart.
The 2D frequency grid's extents are defined to sufficiently cover the synthetic aperture $\mathrm{NA}_\text{synth} = \mathrm{NA}_\text{obj} + \mathrm{NA}_\text{illum}$, which is similarly subdivided into $L_f^2=81^2$ locations.
Crucially, each atom is initialized with a fixed footprint $\sigma_x = \Delta L_x / 2$ in the spatial domain and $\sigma_f = 1/(2\pi\sigma_x)$ in the frequency domain.
Consequently, the number of sampled frequency locations $L_f^2$ is constant with respect to $HW$ (because the frequency footprint $\sigma_f$ and frequency grid extents are both fixed) whereas the number of sampled spatial locations $L_x^2 \propto (\sqrt{HW}/\Delta L_x)^2$ grows linearly with the number of pixels $HW$.
The total number of Gabor atoms $(L_x L_f)^2$ required to represent the sample therefore grows proportionally with the number of pixels, $(L_x L_f)^2 \propto HW$.
Evaluating the forward model in Eq.~\eqref{eq:closed_form_measurement} subsequently incurs a reduced $O(HW)$ asymptotic run time cost.
Memory costs are also bounded by linear $O(HW)$ costs required to store gradient updates for all atoms.

Both methods initialize the HR sample estimate $\tilde{u}(\mathbf{x})$ using the central (brightfield) measurement, which is bilinearly upsampled to the HR grid resolution.
Optimization is then performed over a fixed 100-iteration budget to minimize a mean squared error (MSE) amplitude objective~\cite{yeh2015experimental}
\begin{equation}
	\mathcal{L} = \sum_{m=1}^{M}\operatorname{MSE}\left(\sqrt{I_m}, \sqrt{\tilde{I}_m}\right),
\end{equation}
between observed and predicted measurements using an Adam optimizer~\cite{kingma2014adam}.

\paragraph{Results.}

Run times and peak VRAM consumption of a single optimization pass over a batch of $M$ measurements are recorded across all tested resolutions, averaged over ten passes.
As illustrated in Fig.~\ref{fig:complexity_scaling}, reconstruction using the proposed Gabor frame improves iteration times and memory usage across all tested resolutions, yielding run time reductions of 62\% and memory reductions of 87\% at the maximum tested resolution $HW=2048^2$.
We also measure each method's rate of convergence by plotting the peak signal-to-noise ratio (PSNR) between the recovered and ground-truth sample amplitudes as a function of time in Fig.~\ref{fig:psnr_vs_time}(b).
The results, shown for $HW = 1024^2$, indicate that the achieved PSNR increases more rapidly with our method, hitting its PSNR ceiling in $1.73$\,s versus the $4.49$\,s required by the pixel baseline.
Qualitative results in Fig.~\ref{fig:rec_result}(a) show that both methods achieve similar super-resolution of the sample field's amplitude, resolving bars up to Group 0 Element 6.
The Gabor reconstruction does contain minor artifacts---reflected in its lower PSNR of 24.2\,dB versus the 25.5\,dB achieved by the pixel result---due to slight inaccuracies of the forward model in Eq.~\eqref{eq:closed_form_measurement}, which are discussed in further detail in Sec.~\ref{sec:uncertainty_principle}.

\begin{figure}[t]
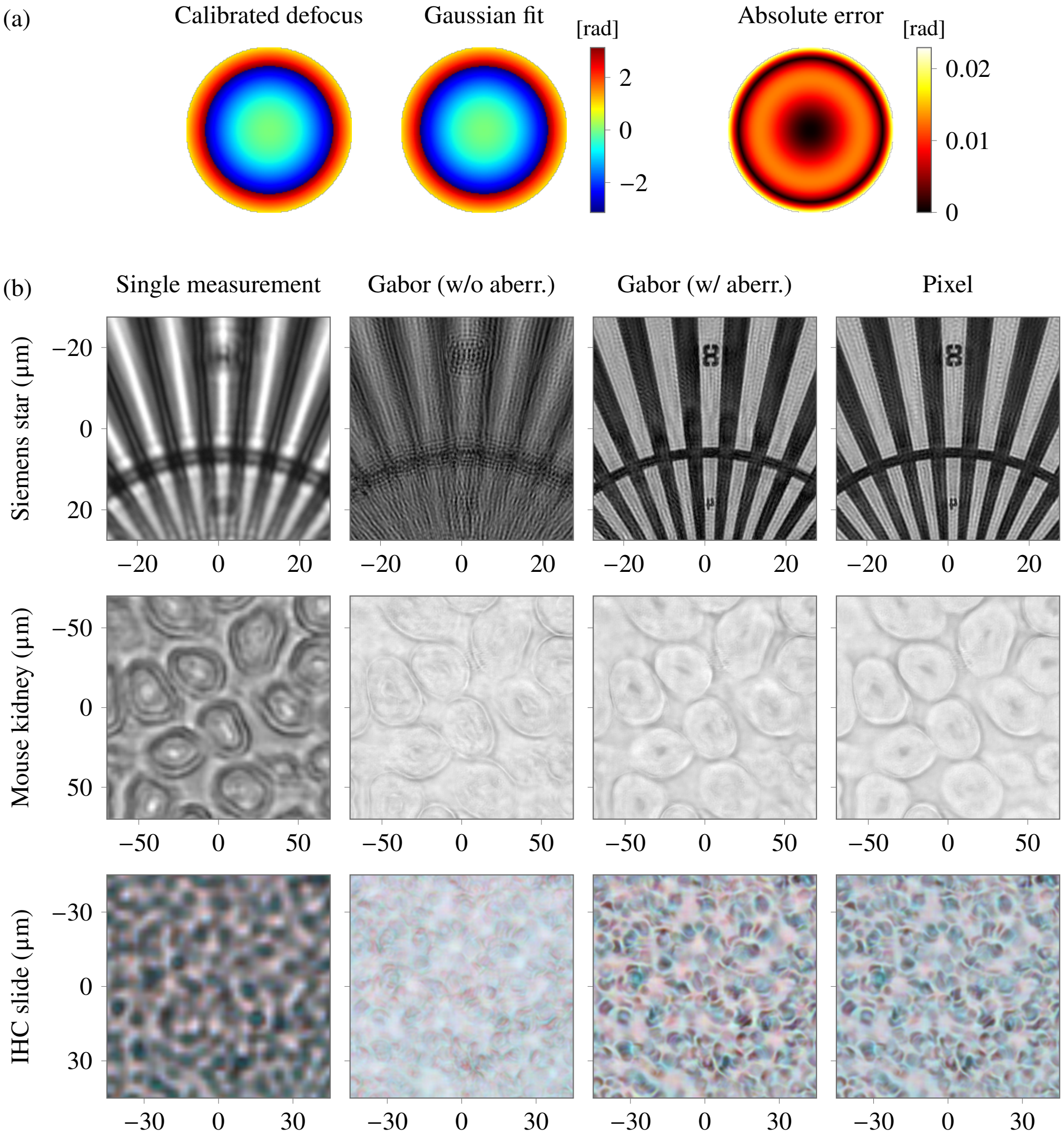

	\small
	\tikzset{every picture/.append style={hang from title}}
	\def\pupilsample{siemens}\def\pupilprefix{siemens}\def\pupiltitle{Calibrated defocus}%
	\noindent\rlap{(a)}\hspace*{37pt}\makebox[\dimexpr\textwidth-39pt]{\input{figs/data/defocus/\pupilsample/defocus_pupil_meta.tex}%
\edef\pupilphasemin{\csname\pupilprefix pupilphasemin\endcsname}%
\edef\pupilphasemax{\csname\pupilprefix pupilphasemax\endcsname}%
\edef\pupilerrmin{\csname\pupilprefix pupilerrmin\endcsname}%
\edef\pupilerrmax{\csname\pupilprefix pupilerrmax\endcsname}%
\begin{tikzpicture}
	\def\pw{2.4}
	\pgfplotsset{pupil/.style={
		image, hide axis, scale only axis, width=\pw cm,
		xmin=-1, xmax=1, ymin=-1, ymax=1,
		},
		cbar unit/.style={after end axis/.append code={
			\node[font=\footnotesize, anchor=south, inner sep=0pt, yshift=3pt]
				at (rel axis cs:0.5,1) {[rad]};
		}},
	}
	\begin{axis}[pupil, title={\pupiltitle}]
		\addplot graphics[xmin=-1, xmax=1, ymin=-1, ymax=1]
			{figs/data/defocus/\pupilsample/defocus_pupil_calibrated.png};
	\end{axis}
	\begin{axis}[
		pupil, at={(\pw cm + 0.3cm, 0)}, title={Gaussian fit},
		colorbar, colormap/jet,
		point meta min=\pupilphasemin, point meta max=\pupilphasemax,
		colorbar style={cbar unit},
		]
		\addplot graphics[xmin=-1, xmax=1, ymin=-1, ymax=1]
			{figs/data/defocus/\pupilsample/defocus_pupil_fit.png};
	\end{axis}
	\begin{axis}[
		pupil, at={(2*\pw cm + 2cm, 0)}, title={Absolute error},
		colorbar, colormap/hot2,
		point meta min=\pupilerrmin, point meta max=\pupilerrmax,
		colorbar style={cbar unit, scaled y ticks=false,
			yticklabel style={/pgf/number format/fixed}},
		]
		\addplot graphics[xmin=-1, xmax=1, ymin=-1, ymax=1]
			{figs/data/defocus/\pupilsample/defocus_pupil_error.png};
	\end{axis}
\end{tikzpicture}%
}
	\par\bigskip
	\noindent\rlap{(b)}\input{figs/tikz/defocus_rec.tex}
	\caption{\textbf{Microscopy slide samples.}
		(a) Gaussians accurately model quadratic phase aberrations (e.g., system defocus shown for a Siemens star resolution target).
		(b) Zoomed-in reconstructions of a Siemens target, a mouse kidney slide, and an immunohistochemistry slide with and without using the aberration-aware forward model.
	}
	\label{fig:defocus_rec_result}
\end{figure}

\subsection{Microscopy data with aberrations}
\label{sec:reconstructing_real_fpm_data}

\begin{table}[!b]
	\centering
	\caption{\textbf{Reconstruction with aberrations.}
		Reconstructions produced by the Gabor method (with the aberration model) more closely match the reference pixel baseline than those produced without it.
		Gabor run times are also faster than those of the pixel baseline over a fixed 100-iteration budget.
	}
	\label{tab:defocus_metrics}
	\newcommand{\defmetcollect}[3]{%
	\pgfplotstableread[col sep=comma]{figs/data/defocus/#1/results.csv}\defmettable
	\pgfplotstablegetrowsof{\defmettable}%
	\pgfmathtruncatemacro{\defmetlast}{\pgfplotsretval - 1}%
	\gdef\defmetsum{0}\gdef\defmetn{0}%
	\foreach \i in {0,...,\defmetlast} {%
		\pgfplotstablegetelem{\i}{method}\of\defmettable
		\ifnum\pdfstrcmp{\pgfplotsretval}{#2}=0
			\pgfplotstablegetelem{\i}{#3}\of\defmettable
			\pgfmathsetmacro{\defmetsum}{\defmetsum + \pgfplotsretval}%
			\xdef\defmetsum{\defmetsum}%
			\pgfmathtruncatemacro{\defmetn}{\defmetn + 1}%
			\xdef\defmetn{\defmetn}%
		\fi
	}%
}
\newcommand{\defmetric}[4]{%
	\defmetcollect{#1}{#2}{#3}%
	\pgfmathsetmacro{\defmetmean}{\defmetsum / \defmetn}%
	\pgfmathprintnumber[fixed, zerofill, precision=#4]{\defmetmean}%
}
\newcommand{\defmettotal}[4]{%
	\defmetcollect{#1}{#2}{#3}%
	\pgfmathprintnumber[fixed, zerofill, precision=#4]{\defmetsum}%
}
\newcommand{\defmetrow}[3]{%
	#1 & #2 & \defmetric{#3}{gabor_nodefocus}{ssim_vs_pixel}{3}
		& \defmetric{#3}{gabor}{ssim_vs_pixel}{3}
		& \defmettotal{#3}{gabor_nodefocus}{runtime_s}{2}
		& \defmettotal{#3}{gabor}{runtime_s}{2}
		& \defmettotal{#3}{pixel}{runtime_s}{2} \\
}
\newcommand{\defmethead}[1]{%
	{\renewcommand{\arraystretch}{1}%
	\begin{tabular}[c]{@{}c@{}}%
		\rule{0pt}{\dimexpr\ht\strutbox+4pt}#1%
		\rule[-\dimexpr\dp\strutbox+4pt]{0pt}{0pt}%
	\end{tabular}}%
}
\setlength{\tabcolsep}{4pt}
\small
\begin{tabular}{|l|l|c|c|c|c|c|}
	\hline
	\multicolumn{1}{|c|}{\multirow{3}{*}{\textbf{Sample}}}
		& \multicolumn{1}{c|}{\multirow{3}{*}{\textbf{Aberration}}}
		& \multicolumn{2}{c|}{\textbf{SSIM $\uparrow$}} & \multicolumn{3}{c|}{\textbf{Time (s) $\downarrow$}} \\
	\cline{3-7}
	& & \defmethead{Gabor\\(w/o aberr.)} & \defmethead{Gabor\\(w/ aberr.)}
		& \defmethead{Gabor\\(w/o aberr.)} & \defmethead{Gabor\\(w/ aberr.)}
		& \defmethead{Pixel} \\
	\hline
	\defmetrow{Siemens star}{Defocus}{siemens}
	\defmetrow{Mouse kidney}{Defocus}{mousekidney}
	\defmetrow{IHC (RGB)}{Defocus}{ihc}
	\defmetrow{Blood smear}{Higher-order}{blood_aberration}
	\hline
\end{tabular}%

\end{table}

To assess the ability of our framework to model optical aberrations using Eq.~\eqref{eq:closed_form_defocus_measurement}, we reconstruct four slide samples captured on real systems---a Siemens star resolution target, a mouse kidney slide, an immunohistochemistry (IHC) slide, and a blood smear---each with its own calibrated pupil aberration.

\paragraph{Optics.}

For this experiment, we use Siemens star target data acquired by Cao~\emph{et al.}~\cite{cao2024high}, which was captured by an optical system with a $10\times$ objective ($\mathrm{NA}_\text{obj} \approx 0.25$) and a pixel pitch of $\Delta x = 0.345$\,$\upmu$m.
The sample was placed $\Delta z = 16$\,$\upmu$m out of focus and monochromatically illuminated by LEDs of wavelength $\lambda=632$\,nm, resulting in $M=45$ measurements with resolution $HW=512^2$.
We also source mouse kidney, IHC, and blood smear slide data from a separate FP dataset captured by Zheng~\emph{et al.}~\cite{zheng2021concept}.
These samples were monochromatically illuminated by $15\times15$ LEDs and imaged through a $2\times$ Nikon objective ($\mathrm{NA}_\text{obj}=0.1$) onto a sensor with pixel pitch $\Delta x = 1.845$\,$\upmu$m, yielding $M=225$ measurements per wavelength.
The mouse kidney sample is imaged at $\lambda = 532$\,nm and defocus distance $\Delta z = 25$\,$\upmu$m. 
The IHC sample is reconstructed independently at wavelengths $\lambda_r = 630$\,nm, $\lambda_g=532$\,nm, and $\lambda_b=475$\,nm with corresponding calibrated defocus distances $\Delta z_r = -75$\,$\upmu$m, $\Delta z_g = -35$\,$\upmu$m, and $\Delta z_b = -30$\,$\upmu$m.
The blood smear is imaged at $\lambda = 630$\,nm and contains higher-order aberrations.
A full table containing optical system and Gabor lattice parameters is provided in Supplement 1.

\paragraph{Results.}

Prior to optimization, we fit a Gaussian phase profile to the aberrated pupil over 500 iterations, which is subsequently used during reconstruction to compute the aberration-aware forward model described by Eq.~\eqref{eq:closed_form_defocus_measurement}.
In this experiment, the pixel baseline serves as a reference which (relatively) accurately models field propagation through an aberrated optical system.
As shown in Fig.~\ref{fig:defocus_rec_result}, reconstructions produced using the non-aberration-aware forward model in Eq.~\eqref{eq:closed_form_measurement} contain strong blur artifacts caused by model mismatch.
Conversely, reconstructing with the aberration-aware model from Eq.~\eqref{eq:closed_form_defocus_measurement} produces qualitatively sharper results.
We quantify this improvement by measuring the structural similarity index measure (SSIM)~\cite{wang2004image} of these results compared to the reference pixel baseline.
These scores, reported in Table~\ref{tab:defocus_metrics}, indicate strong dissimilarity between the pixel reference and results achieved using the non-aberration-aware model---it achieves, for instance, an SSIM of 0.37 on the Siemens target.
In contrast, scores achieved using the aberration-aware model indicate close similarity with the reference---giving an improved SSIM of 0.94 for the same Siemens sample.
Improvements are smallest (i.e., an increase in SSIM of 0.11) for the blood smear sample, due to approximation errors which are discussed in Sec.~\ref{sec:modeling_arbitrary_pupil_aberrations}.
Similar to simulated results in Sec.~\ref{sec:benchmarking_run_time_and_memory}, the Gabor method reconstructs every sample faster than the pixel baseline, achieving speedups between $1.2\times$ for the Siemens sample and $3.7\times$ for the blood smear.

\section{Limitations}
\label{sec:limitations}

\subsection{The uncertainty principle}
\label{sec:uncertainty_principle}

The uncertainty principle~\cite{gabor1946theory} states that a Gabor atom's uncertainty---or \emph{locality}---in one domain can only be reduced at the expense of increasing its uncertainty in the other domain.
This relationship is more formally (and succinctly) described by $\sigma_x\sigma_f = 1/(2\pi)$, where an atom's footprint in space $\sigma_x$ and frequency $\sigma_f$ are inversely related.
In our proposed FP reconstruction method, atoms should ideally have strong locality in space---giving them a small, computationally bounded footprint---and also in frequency---minimizing approximation errors when modeling the pupil function in Eq.~\eqref{eq:pupil_function}.
However, due to fundamental limitations imposed by the uncertainty principle, their footprint in phase-space is necessarily non-zero.
Consequently, the forward model in Eq.~\eqref{eq:closed_form_measurement} is approximate near the pupil boundary---atoms whose centers lie just inside the pupil are retained (leaking energy beyond the cutoff), while those just outside are discarded (omitting energy that should pass through)---which leads to the reconstruction artifacts observed in Fig.~\ref{fig:rec_result}.
The severity of said artifacts can be mitigated by shrinking each atom's size in frequency $\sigma_f$, but this comes at the cost of longer computational run times, due to subsequent increases in the atom's spatial size $\sigma_x$.

\begin{figure}[t]
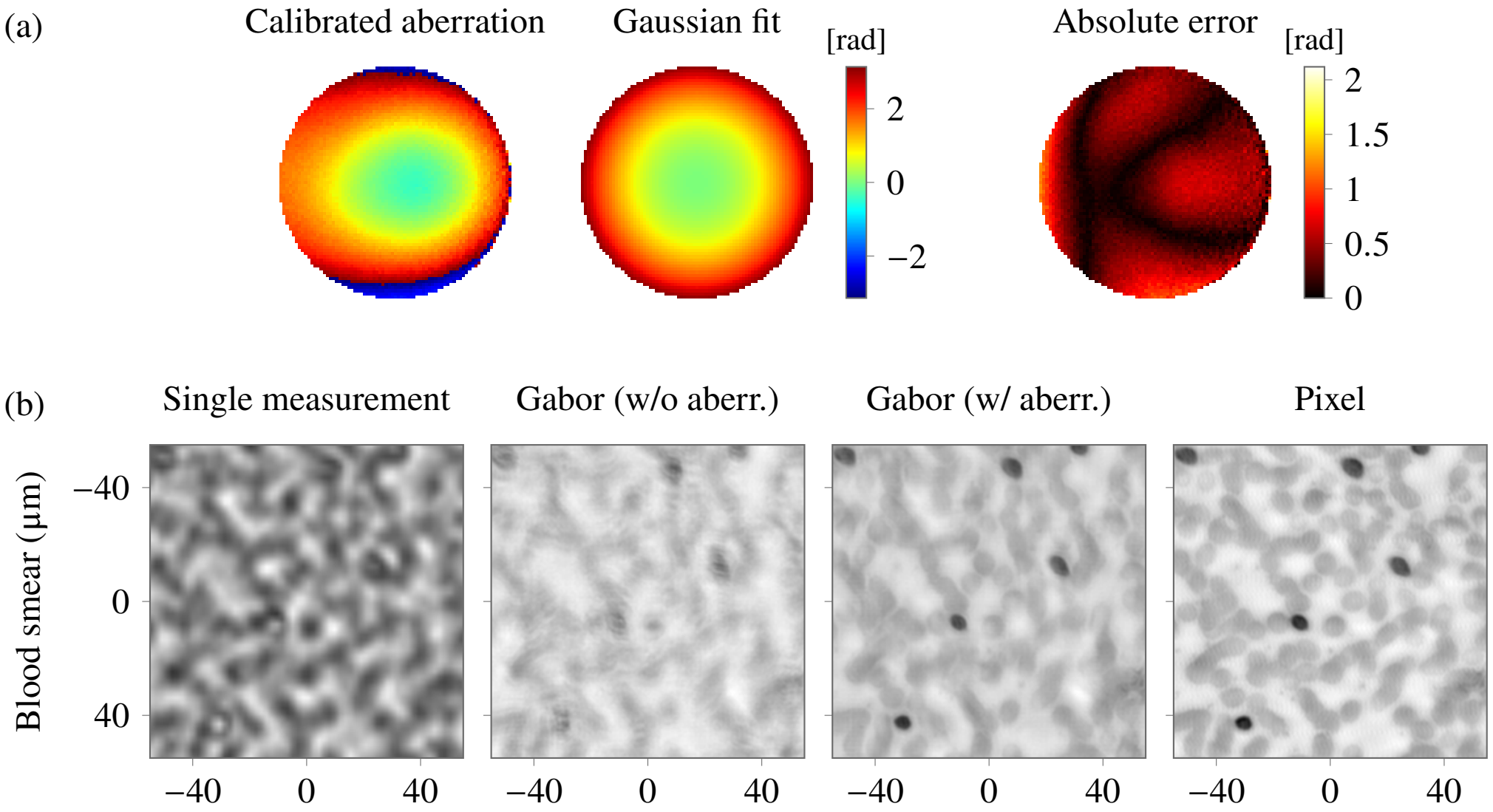

	\small
	\tikzset{every picture/.append style={hang from title}}
	\def\pupilsample{blood_aberration}\def\pupilprefix{bloodaberration}%
	\def\pupiltitle{Calibrated aberration}%
	\noindent\rlap{(a)}\hspace*{37pt}\makebox[\dimexpr\textwidth-39pt]{\input{figs/data/defocus/\pupilsample/defocus_pupil_meta.tex}%
\edef\pupilphasemin{\csname\pupilprefix pupilphasemin\endcsname}%
\edef\pupilphasemax{\csname\pupilprefix pupilphasemax\endcsname}%
\edef\pupilerrmin{\csname\pupilprefix pupilerrmin\endcsname}%
\edef\pupilerrmax{\csname\pupilprefix pupilerrmax\endcsname}%
\begin{tikzpicture}
	\def\pw{2.4}
	\pgfplotsset{pupil/.style={
		image, hide axis, scale only axis, width=\pw cm,
		xmin=-1, xmax=1, ymin=-1, ymax=1,
		},
		cbar unit/.style={after end axis/.append code={
			\node[font=\footnotesize, anchor=south, inner sep=0pt, yshift=3pt]
				at (rel axis cs:0.5,1) {[rad]};
		}},
	}
	\begin{axis}[pupil, title={\pupiltitle}]
		\addplot graphics[xmin=-1, xmax=1, ymin=-1, ymax=1]
			{figs/data/defocus/\pupilsample/defocus_pupil_calibrated.png};
	\end{axis}
	\begin{axis}[
		pupil, at={(\pw cm + 0.3cm, 0)}, title={Gaussian fit},
		colorbar, colormap/jet,
		point meta min=\pupilphasemin, point meta max=\pupilphasemax,
		colorbar style={cbar unit},
		]
		\addplot graphics[xmin=-1, xmax=1, ymin=-1, ymax=1]
			{figs/data/defocus/\pupilsample/defocus_pupil_fit.png};
	\end{axis}
	\begin{axis}[
		pupil, at={(2*\pw cm + 2cm, 0)}, title={Absolute error},
		colorbar, colormap/hot2,
		point meta min=\pupilerrmin, point meta max=\pupilerrmax,
		colorbar style={cbar unit, scaled y ticks=false,
			yticklabel style={/pgf/number format/fixed}},
		]
		\addplot graphics[xmin=-1, xmax=1, ymin=-1, ymax=1]
			{figs/data/defocus/\pupilsample/defocus_pupil_error.png};
	\end{axis}
\end{tikzpicture}%
}
	\par\bigskip
	\noindent\rlap{(b)}\input{figs/tikz/aberration_rec.tex}
	\caption{\textbf{Higher-order aberrations.}
		(a) Higher-order aberrations present in the blood smear measurements cannot be accurately represented by a single Gaussian.
		(b) Reconstructions produced by the Gabor method, with and without modeling the aberration.
		Approximation errors in the Gaussian fit result in less sharp reconstructions compared to the pixel baseline.
	}
	\label{fig:aberration_rec}
\end{figure}

\subsection{Higher-order aberrations}
\label{sec:modeling_arbitrary_pupil_aberrations}

As outlined in Sec.~\ref{sec:modeling_aberrations}, the aberration-aware forward model described by Eq.~\eqref{eq:closed_form_defocus_measurement} handles phase aberrations up to the second order.
Higher-order aberrations present an additional challenge in that they cannot be accurately represented by a single Gaussian, as evidenced by Fig.~\ref{fig:aberration_rec}(a).
Recent work on Gaussian splatting~\cite{kerbl2023gaussian, zhang2024gaussianimage, wu2024recent} has shown that natural signals, such as images, can be accurately represented by a sum of many Gaussians, thus presenting a potential solution to the aforementioned challenge.
This, however, incurs a multiplicatively scaling computational cost---forward propagation now requires computing a product between every Gaussian (of the potentially many required to fit higher-order aberrations) and every Gabor atom.
Moreover, as more Gaussians are used to fit the aberration, their individual footprints are likely to shrink.
Multiplying Gabor atoms by Gaussians that are small in the frequency domain expands each atom's footprint in space, increasing computational burdens further.

\section{Discussion}
\label{sec:discussion}

It is well known that, as with Gabor atoms, the Fourier transform of a Gaussian is itself a Gaussian~\cite{goodman1969introduction,choi2025gaussian}, which naturally raises the question of whether the closed-form FP propagation described by Eq.~\eqref{eq:closed_form_measurement} can similarly be achieved using pure Gaussians.
In short, the answer to this is yes; however, the performance of such a method has a much less desirable trade-off space compared to using Gabor atoms.
This primarily stems from the fact that the position of a Gaussian can only be specified in one domain---it either has position $\mathbf{p}$ in space or $\boldsymbol{\nu}$ in frequency, but not both.
Therefore, if we represent the complex sample using Gaussians with spatial positions $\mathbf{p}$, then applying the pupil function in Eq.~\eqref{eq:pupil_function} becomes difficult, as the Gaussians have no position in the frequency domain on which to filter on.
Conversely, if we instead represent the sample's spectrum using many small Gaussians with spatial frequency positions $\boldsymbol{\nu}$, then---following the uncertainty principle---the footprint of each Gaussian becomes proportionally wide in the spatial domain, resulting in a significant run time penalty.
To shed light on this trade-off space, we implement and empirically validate a Gaussian variant of our closed-form Gabor method, for which results are provided in Supplement 1.
As alluded to in Sec.~\ref{sec:introduction}, though Gaussian splatting for Fourier ptychography has been proposed by Zhao~\emph{et al.}~\cite{zhao2026gaussian}, their implementation does not leverage the aforementioned closed-form Fourier transform properties and thus---while nonetheless serving as a compressive representation---does not address the run time complexity problems we seek to solve in this work.
In the same vein, Gabor splatting, which was introduced by Wurster~\emph{et al.}~\cite{wurster2024gabor} as a straightforward extension of 2D Gaussian splatting, does not exploit the properties which lead to our closed-form, FFT-free framework.

\section{Conclusion}
\label{sec:conclusion}

We identify the intermediate dense pixel grid---onto which current FP reconstruction algorithms rasterize their sample representations for propagation---as a fundamental limitation.
Since pixels lack joint locality in the space and frequency domains, propagation requires global FFTs, which incur $O(HW \log HW)$ run time costs that scale with the number of sensor pixels $HW$.
To alleviate these computational burdens, we propose a novel representation of the sample's complex field that uses Gabor atoms, which are local in phase-space by construction.
Using this Gabor representation, we subsequently derive an FFT-free forward propagation model in closed form, enabling FP reconstruction with $O(HW)$ bounded run time and memory costs, down from the $O(HW \log HW)$ run time and $O(s^2 HW)$ memory costs associated with existing approaches.
To validate these theoretical bounds, we benchmark reconstruction results using our FFT-free method versus a traditional FFT-based method on a simulated dataset and observe reduced computational costs across all tested resolutions.
We additionally extend the closed-form forward model to account for quadratic phase aberrations, such as defocus, and validate this \emph{aberration-aware} model on real FP datasets containing aberrated microscopy slide data, achieving results which closely match the reference baseline.

\begin{backmatter}
\bmsection{Funding}
This work was supported in part by the Joint Directed Energy Transition Office (JDETO).

\bmsection{Disclosures} The views expressed in this article are those of the authors and do not necessarily reflect the official policy or position of the United States Air Force Academy, the Air Force, the Department of Defense, or the U.S. Government. This work is approved for public release; distribution is unlimited. Public Affairs release approval \#USAFA-AW-2026-1041.

\bmsection{Data availability} Data underlying the results presented in this paper are available in Refs.~\cite{cao2024high, zheng2021concept}.

\bmsection{Supplemental document}
See Supplement 1 for supporting content.

\end{backmatter}

\bibliography{refs}

\newpage
\clearpage
\appendix

\setcounter{equation}{0}
\setcounter{figure}{0}
\setcounter{table}{0}
\renewcommand{\theequation}{S\arabic{equation}}
\renewcommand{\thefigure}{S\arabic{figure}}
\renewcommand{\thetable}{S\arabic{table}}
\renewcommand{\theHequation}{S\arabic{equation}}
\renewcommand{\theHfigure}{S\arabic{figure}}
\renewcommand{\theHtable}{S\arabic{table}}

\section{FFT-free forward model with Gaussians}

In this section, we define an alternative \emph{Gaussian} variant of the Gabor parameterization in Eq.~\eqref{eq:gabor_definition} of the main text, to highlight the shortcomings of such a method.
By definition, Gaussians are simply Gabor atoms without carrier frequencies.
However, the omission of these frequencies exposes a key limitation of Gaussians as a representation of optical signals, namely: the Fourier transform of a Gaussian is itself a \emph{zero-mean} Gaussian.
Formally, the Fourier transform of a Gaussian,
\begin{equation}
	A\exp\left(-\frac{\|\mathbf{x}-\mathbf{p}\|^2}{2\sigma_x^2}\right),
\end{equation}
defined in the spatial domain with position $\mathbf{p}$ yields a zero-mean Gaussian,
\begin{equation}
	\frac{A}{2 \pi \sigma_f^2} \exp\left(-\frac{\|\mathbf{f}\|^2}{2\sigma_f^2}\right) \exp(-i 2 \pi \mathbf{p}^T \mathbf{f}),
\end{equation}
defined in the frequency domain~\cite{choi2025gaussian}.
This property becomes particularly problematic for modeling non-global operations at the pupil plane, such as the circular aperture function in Eq.~\eqref{eq:pupil_function}.
Under our proposed Gabor framework, this is modeled by simply discarding atoms whose frequencies $\boldsymbol{\nu}$ fall outside the cutoff frequency $f_\text{c}$. However, with pure Gaussians, this process is non-trivial to model, since all Gaussians necessarily collapse to the same spatial frequency position $\boldsymbol{\nu} = \mathbf{0}$.

These problems can be circumvented to a degree---but not without significant computational trade-offs, which are discussed below---by choosing to represent the sample at the pupil plane, rather than at the image plane, such that each Gaussian 
\begin{equation}
	h(\mathbf{f}) = A \exp\left(-\frac{\|\mathbf{f}-\boldsymbol{\nu}\|^2}{2 \sigma_f^2}\right)
	\label{eq:gaussian_definition}
\end{equation}
has locality and unique position $\boldsymbol{\nu}$ in the frequency domain.
Now, application of the circular aperture is achievable by following the same filtering process as the Gabor method.
Modeling of optical aberrations can similarly be achieved by following the process described in Sec.~\ref{sec:modeling_aberrations}, since the product of Gaussians is itself a Gaussian~\cite{gabor1946theory}.
Adopting the aberration model from Eq.~\eqref{eq:defocus_pupil}, the closed-form Gaussian FP forward model is therefore written as
\begin{equation}
	\tilde{I}(\mathbf{x}) = \left| \sum_{j \in \mathcal{S}} A_{j}^\prime \exp\left(-\frac{\|\mathbf{x}-\mathbf{p}_{j}^\prime \|^2}{2\sigma_x^{\prime 2}}\right) \exp(i 2 \pi \boldsymbol{\nu}_{j}^{\prime T} \mathbf{x}) \right|^2,
	\label{eq:closed_form_gaussian_measurement}
\end{equation}
where the set $\mathcal{S}$ and the shifted positions $\boldsymbol{\nu}_j^\prime = \boldsymbol{\nu}_j + \mathbf{t}$ are defined as in Eq.~\eqref{eq:closed_form_measurement}, with amplitudes, variances, and positions given, respectively, by
\begin{equation}
	A^\prime = \frac{A}{2 \pi \sigma_x^{\prime 2}} \exp\left( i \frac{d\lambda^2\|\boldsymbol{\nu}^\prime\|^2}{\mathrm{NA}_\text{obj}^2} \right), \quad
	\sigma^{\prime 2}_x = \frac{1}{4 \pi^2 \sigma_f^2} - i\frac{d\lambda^2}{2 \pi^2 \mathrm{NA}_\text{obj}^2}, \quad
	\mathbf{p}^\prime = - \frac{d\lambda^2}{\pi \mathrm{NA}_\text{obj}^2}\boldsymbol{\nu}^\prime.
\end{equation}

\paragraph{Computational complexity.}

Consider measurements composed of $HW$ pixels with pitch $\Delta x$, such that the FOV has physical width $\sqrt{HW}\Delta x$, and the frequency domain is discretized into bins of width $\Delta f = 1 / (\sqrt{HW}\,\Delta x)$.
For direct comparison, wherever possible, we adhere to the implementation details of the Gabor method described in Sec.~\ref{sec:benchmarking_run_time_and_memory} in our construction of the Gaussian baseline.
Specifically, we define Gaussians such that their only free parameter is their complex amplitude $A$ (i.e., their spatial frequency position $\boldsymbol{\nu}$ and variance in the frequency domain $\sigma_f^2$ are constants).
Likewise, their frequency positions are initialized on a uniformly sampled 2D grid with extents covering the synthetic aperture $2\,\mathrm{NA}_\text{synth}/\lambda$ and spacing $\Delta L_f = \delta\,\Delta f$, where $\delta = 0.8$ in our experiments.

\begin{figure}[t]
	\centering
	\small
	\pgfplotstableread[col sep=comma]{figs/data/gauss/benchmark.csv}\gaussbenchtable
\pgfplotstablegetrowsof{\gaussbenchtable}
\pgfmathtruncatemacro{\benchlast}{\pgfplotsretval - 1}
\foreach \col in {n, time_mean_px, time_mean_gauss, time_mean_gabor,
		mem_mean_px, mem_mean_gauss, mem_mean_gabor} {
	\pgfplotstablegetelem{\benchlast}{\col}\of\gaussbenchtable
	\expandafter\xdef\csname gaussbench@\col\endcsname{\pgfplotsretval}
}
\def\benchend#1{\csname gaussbench@#1\endcsname}
\begin{tikzpicture}[end/.style={anchor=south east, inner sep=2pt, xshift=-3pt, yshift=1pt}]
	\begin{groupplot}[
		paper,
		group style={group size=2 by 1, horizontal sep=2.3cm},  %
		width=0.46\textwidth, height=4.6cm,
		xmode=log, log basis x=2,
		xtick=data,
		xticklabel={$\pgfmathparse{int(round(2^\tick))}\pgfmathprintnumber{\pgfmathresult}^2$},
		xlabel={\# of pixels},
		ymin=0,
		enlarge x limits=0.06,
		clip=false,
		]
		\nextgroupplot[title={{Run time per iteration}\strut}, ylabel={ms}, legend pos=north west]
		\addplot[pixel, dots] table[x=n, y=time_mean_px] {\gaussbenchtable};
		\addlegendentry{Pixel}
		\addplot[gauss, dots] table[x=n, y=time_mean_gauss] {\gaussbenchtable};
		\addlegendentry{Gaussian}
		\addplot[gabor, dots] table[x=n, y=time_mean_gabor] {\gaussbenchtable};
		\addlegendentry{Gabor}
		\node[end, text=gaussgold] at (axis cs:\benchend{n},\benchend{time_mean_gauss})
			{\pgfmathprintnumber[fixed, precision=0]{\benchend{time_mean_gauss}}\,ms};
		\node[end, anchor=west, xshift=3pt, yshift=0pt, text=pixelblue]
			at (axis cs:\benchend{n},\benchend{time_mean_px})
			{\pgfmathprintnumber[fixed, precision=0]{\benchend{time_mean_px}}\,ms};
		\node[end, anchor=west, xshift=3pt, yshift=0pt, text=umdred]
			at (axis cs:\benchend{n},\benchend{time_mean_gabor})
			{\pgfmathprintnumber[fixed, precision=0]{\benchend{time_mean_gabor}}\,ms};

		\nextgroupplot[title={{Peak memory}\strut}, ylabel={GiB}]
		\addplot[pixel, dots] table[x=n, y=mem_mean_px] {\gaussbenchtable};
		\addplot[gauss, dots] table[x=n, y=mem_mean_gauss] {\gaussbenchtable};
		\addplot[gabor, dots] table[x=n, y=mem_mean_gabor] {\gaussbenchtable};
		\node[end, text=pixelblue] at (axis cs:\benchend{n},\benchend{mem_mean_px})
			{\pgfmathprintnumber[fixed, precision=2]{\benchend{mem_mean_px}}\,GiB};
		\node[end, anchor=south west, xshift=3pt, yshift=0pt, text=gaussgold]
			at (axis cs:\benchend{n},\benchend{mem_mean_gauss})
			{\pgfmathprintnumber[fixed, precision=2]{\benchend{mem_mean_gauss}}\,GiB};
		\node[end, anchor=north west, xshift=3pt, yshift=0pt, text=umdred]
			at (axis cs:\benchend{n},\benchend{mem_mean_gabor})
			{\pgfmathprintnumber[fixed, precision=2]{\benchend{mem_mean_gabor}}\,GiB};
	\end{groupplot}
\end{tikzpicture}%
	\caption{\textbf{Computational complexity scaling of the Gaussian baseline.}
		The closed-form Gaussian method exhibits the poorest run time scaling as a function of the number of measurement pixels, whereas its peak memory usage scales relatively well (achieving similar performance to the Gabor method).
	}
	\label{fig:gauss_complexity_scaling}
\end{figure}
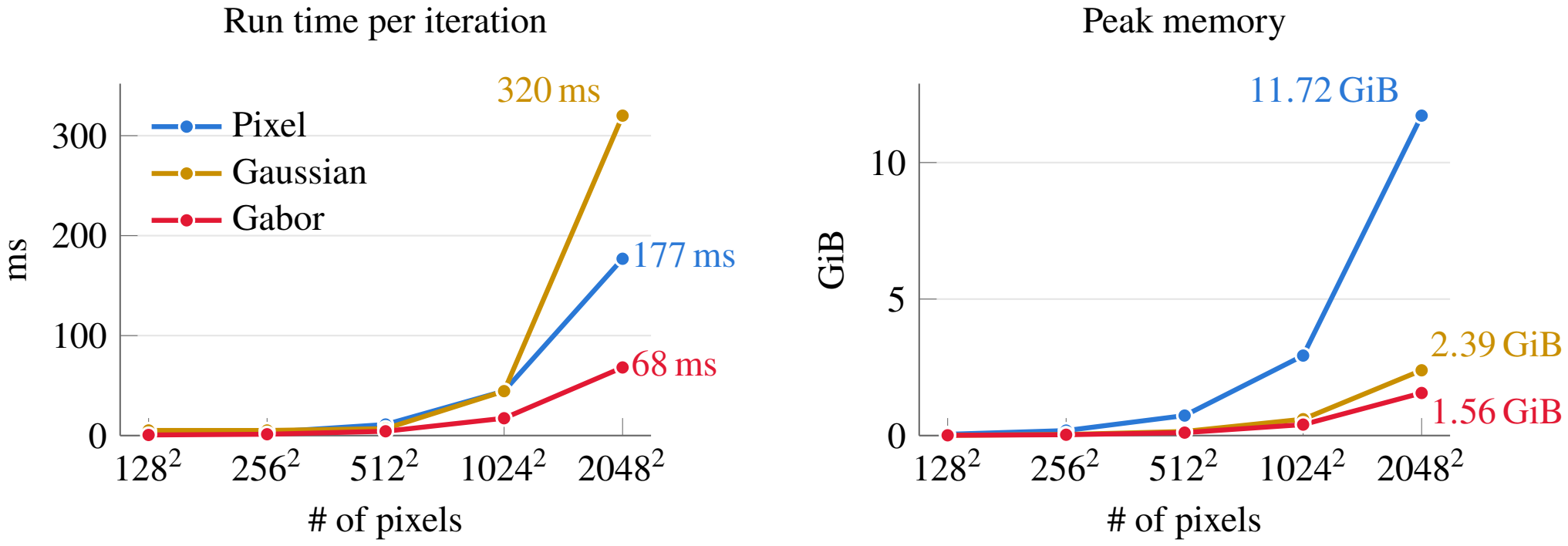

\begin{figure}[t]
	\small
	\tikzset{every picture/.append style={hang from title}}
	\noindent\rlap{(a)}\input{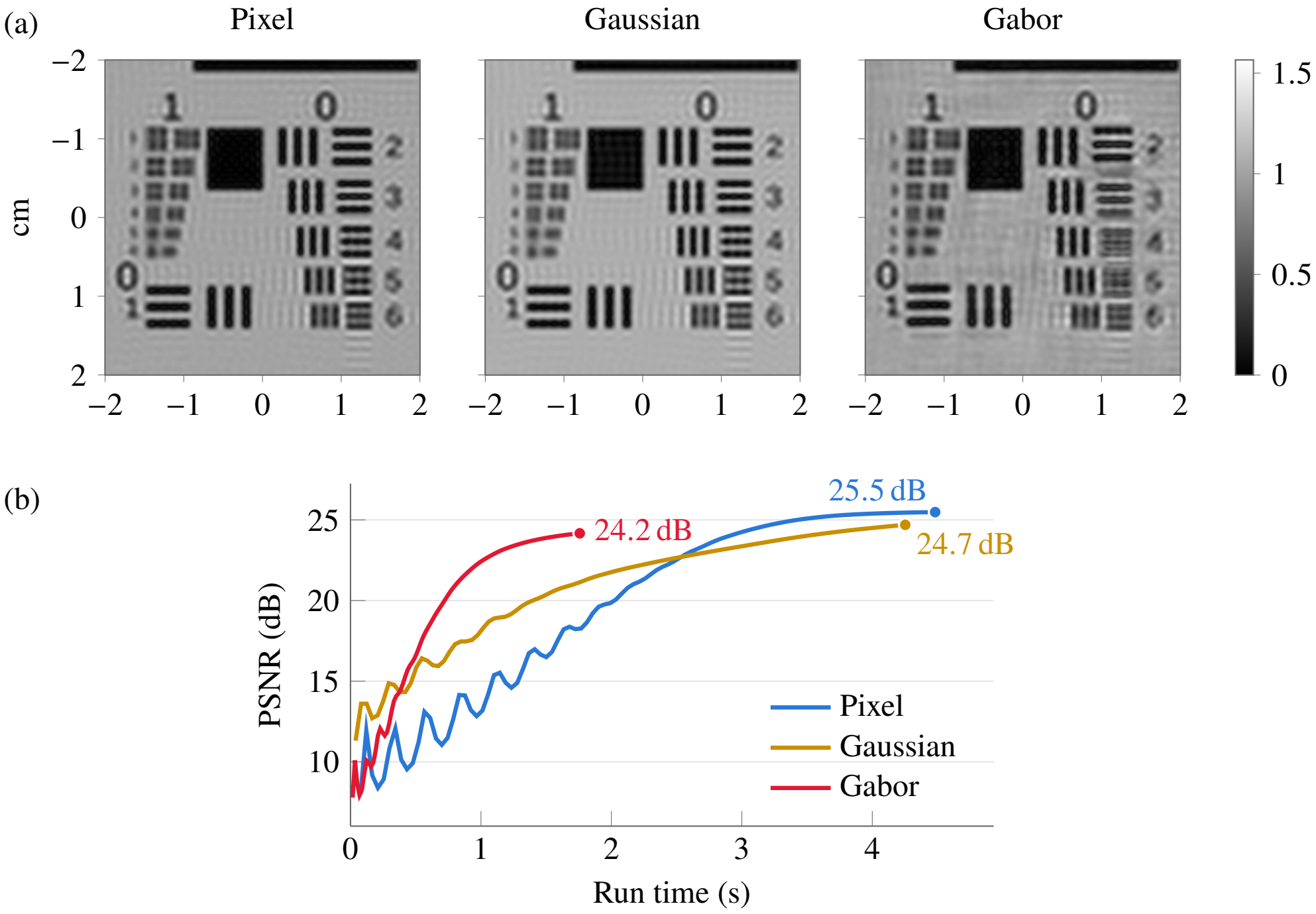}%
\pgfmathsetmacro{\reczoomhx}{(\reczoomxmax - \reczoomxmin) / 2}%
\pgfmathsetmacro{\reczoomhy}{(\reczoomymax - \reczoomymin) / 2}%
\def\gaussreczoom#1#2{%
	\nextgroupplot[#2,
		xmin=-\reczoomhx, xmax=\reczoomhx, ymin=-\reczoomhy, ymax=\reczoomhy,
		xtick={-2,...,2}, ytick={-2,...,2}]
	\addplot graphics[xmin=-\reczoomhx, xmax=\reczoomhx, ymin=\reczoomhy, ymax=-\reczoomhy]
		{figs/data/gauss/rec_#1_zoom.png};
}%
\pgfmathsetlengthmacro{\gaussrecw}{(\textwidth - 74pt - 2*0.65cm) / 3}%
\begin{tikzpicture}
	\begin{groupplot}[
		image,
		group style={group size=3 by 1, horizontal sep=0.65cm},
		scale only axis, width=\gaussrecw, height=\gaussrecw,
		y dir=reverse,  %
		colormap/blackwhite,
		point meta min=\recvmin, point meta max=\recvmax,
		]
		\gaussreczoom{pixel}{title={Pixel}, ylabel={cm}}
		\gaussreczoom{gauss}{title={Gaussian}, yticklabels={}}
		\gaussreczoom{gabor}{title={Gabor}, yticklabels={}}
	\end{groupplot}
	\pgfpointdiff{\pgfpointanchor{group c3r1}{south east}}{\pgfpointanchor{group c3r1}{north east}}
	\pgfgetlastxy{\recdx}{\recbarh}
	\pgfplotscolorbardrawstandalone[
		colormap/blackwhite,
		point meta min=\recvmin, point meta max=\recvmax,
		colorbar style={
			image colorbar,
			at={($(group c3r1.north east) + (0.25cm, 0)$)}, anchor=north west,
			height=\recbarh,
		},
	]
\end{tikzpicture}%
	\par\bigskip
	\noindent\rlap{(b)}\hfill\pgfplotstableread[col sep=comma]{figs/data/gauss/psnr_vs_time.csv}\gausspsnrtable
\pgfplotstablegetrowsof{\gausspsnrtable}%
\pgfmathtruncatemacro{\psnrlast}{\pgfplotsretval - 1}%
\foreach \col in {time_px, psnr_px, time_gauss, psnr_gauss, time_gabor, psnr_gabor} {%
	\pgfplotstablegetelem{\psnrlast}{\col}\of\gausspsnrtable
	\expandafter\xdef\csname gausspsnr@\col\endcsname{\pgfplotsretval}%
}%
\def\psnrend#1{\csname gausspsnr@#1\endcsname}%
\begin{tikzpicture}[
	end/.style={anchor=south east, inner sep=2pt, yshift=1pt},
	trim axis left, trim axis right,
	]
	\begin{axis}[
		paper,
		width=0.6\textwidth, height=5cm,
		xlabel={Run time (s)},
		ylabel={PSNR (dB)},
		xmin=0,
		clip=false,
		legend pos=south east,
		]
		\addplot[pixel] table[x=time_px, y=psnr_px] {\gausspsnrtable};
		\addlegendentry{Pixel}
		\addplot[gauss] table[x=time_gauss, y=psnr_gauss] {\gausspsnrtable};
		\addlegendentry{Gaussian}
		\addplot[gabor] table[x=time_gabor, y=psnr_gabor] {\gausspsnrtable};
		\addlegendentry{Gabor}
		\addplot[pixel, dots, forget plot] coordinates {(\psnrend{time_px},\psnrend{psnr_px})};
		\addplot[gauss, dots, forget plot] coordinates {(\psnrend{time_gauss},\psnrend{psnr_gauss})};
		\addplot[gabor, dots, forget plot] coordinates {(\psnrend{time_gabor},\psnrend{psnr_gabor})};
		\node[end, text=pixelblue] at (axis cs:\psnrend{time_px},\psnrend{psnr_px})
			{\pgfmathprintnumber[fixed, zerofill, precision=1]{\psnrend{psnr_px}}\,dB};
		\node[end, anchor=north west, xshift=1pt, yshift=-1pt, text=gaussgold]
			at (axis cs:\psnrend{time_gauss},\psnrend{psnr_gauss})
			{\pgfmathprintnumber[fixed, zerofill, precision=1]{\psnrend{psnr_gauss}}\,dB};
		\node[end, anchor=west, xshift=2pt, yshift=0pt, text=umdred]
			at (axis cs:\psnrend{time_gabor},\psnrend{psnr_gabor})
			{\pgfmathprintnumber[fixed, zerofill, precision=1]{\psnrend{psnr_gabor}}\,dB};
	\end{axis}
\end{tikzpicture}%
\hfill\null
	\caption{\textbf{Reconstruction quality of the Gaussian baseline.}
		(a) Zoomed-in reconstructions of the boxed region from Fig.~\ref{fig:rec_result}(a) using the pixel, Gaussian, and Gabor methods.
		(b) The Gaussian baseline achieves comparable PSNR to the Gabor method, but requires over twice the run time for a 100-iteration budget.
	}
	\label{fig:gauss_rec_result}
\end{figure}

Theoretically speaking, as the measurement resolution $HW$ grows, the size of each frequency bin shrinks proportionally, such that additional bins---and hence more Gaussians---are required to cover the synthetic aperture.
Hence, the number of Gaussians is related to the number of measurement pixels by
\begin{equation}
	L_f^2 = \left(\frac{2\,\mathrm{NA}_\text{synth}}{\lambda\,\delta\,\Delta f}\right)^2 = \left(\frac{2\,\mathrm{NA}_\text{synth}\sqrt{HW}\Delta x}{\lambda\delta}\right)^2 \propto HW.
	\label{eq:gauss_memory_scaling}
\end{equation}
By the same argument, the number of Gaussians that fall inside the pupil of any single measurement $|\mathcal{S}|$ also grows linearly with $HW$.
To make matters worse, due to the uncertainty principle, the footprint of each Gaussian in the image plane must also grow proportionally with $HW$.
As shown in Eq.~\eqref{eq:closed_form_gaussian_measurement}, a Gaussian positioned at $\boldsymbol{\nu}$ in frequency maps to an image-plane Gaussian centered at $\mathbf{p}^\prime$ (i.e., a zero-mean Gaussian, ignoring minor defocus shifts).
Consequently, since---unlike for Gabor atoms---$\mathbf{p}^\prime$ cannot be set to uniformly sample the FOV, each Gaussian must span the entire FOV in order to faithfully model measurements $I(\mathbf{x})$.
This restriction demands a shrinking of the frequency footprint $\sigma_f = \sqrt{\delta}\,\Delta f / 2$ and a corresponding expansion of the spatial footprint,
\begin{equation}
	\sigma_x = \frac{1}{2\pi\sigma_f} = \frac{\sqrt{HW}\Delta x}{\pi\sqrt{\delta}},
\end{equation}
of each Gaussian.
Together, these two effects compound---the number of Gaussians scales with $HW$ and each of the $HW$ pixels receives contributions from all Gaussians---such that evaluating the closed-form forward model in Eq.~\eqref{eq:closed_form_gaussian_measurement} incurs run time costs bounded by $O((HW)^2)$.
Memory costs are governed solely by the number of Gaussians $L_f^2$, which, as shown in Eq.~\eqref{eq:gauss_memory_scaling}, is asymptotically bounded by $O(HW)$.
Benchmark results in Fig.~\ref{fig:gauss_complexity_scaling} support this analysis; the Gaussian baseline runs nearly $2\times$ slower, but consumes $5\times$ less memory, compared to the pixel baseline at $2048^2$ resolution.
Qualitative results in Fig.~\ref{fig:gauss_rec_result} show that the Gaussian baseline achieves slightly better reconstruction quality than the Gabor result; this likely stems from its comparatively smaller frequency footprint $\sigma_f$, which reduces errors caused by aperture model mismatch, as previously discussed in Sec.~\ref{sec:uncertainty_principle}.

\section{Implementation details}

All methods are initialized using the on-axis brightfield measurement's amplitude, which is bilinearly upsampled onto the HR grid.
For the Gabor method, initial amplitudes $A$ are computed in closed form by a regularized least-squares fit of the rendered atoms to the brightfield image.
For the Gaussian baseline, these amplitudes are bilinearly sampled from the image's spectrum at each Gaussian's center.
After optimization, Gabor atoms and Gaussians are rasterized onto the $4\times$ upsampled HR grid to form the final reconstructed images.

In our experiments, optimization is performed over 100 iterations using an Adam optimizer with learning rates of $1 \times 10^{-3}$, $3\times10^{-4}$, and $3\times10^{-3}$ for the pixel, Gaussian, and Gabor methods, respectively.
Similar to the simulated experiment in Sec.~\ref{sec:benchmarking_run_time_and_memory}, the Gabor lattice is constructed to cover the square band spanned by the synthetic aperture.
For efficiency, each atom is truncated at $3\sigma_x$ from its center, such that each LR pixel only sums over atoms from its own tile and its nearest neighboring tiles.

\begin{figure}[t]
	\centering
	\begin{tikzpicture}[
	x=1cm, y=1cm,
	lbl/.style={font=\small, text=black},
	plane/.style={umdgray!60, densely dotted, line width=0.6pt},
	dir/.style={-{Stealth[length=5pt]}, line width=1pt},
	]
	\pgfmathsetmacro{\f}{(\textwidth / 1cm - 1.31) / 4.4}
	\pgfmathsetmacro{\tilt}{atan(0.9 / \f)}  %
	\pgfmathsetmacro{\lz}{0.4 * \f}  %

	\def\H{1.75}  %
	\def\a{0.45}  %
	\definecolor{beam}{HTML}{2A78D6}     %

	\draw[umdlight, line width=0.6pt] (0, 0) -- (4*\f+0.4, 0);  %
	\foreach \x in {0, 2*\f, 4*\f}
	\draw[plane] (\x, -\H) -- (\x, \H);

	\foreach \x in {\f, 3*\f} {
		\draw[lens] (\x, 0) ellipse (0.15 and \H);
		\node[lbl, below] at (\x, -\H) {Lens\strut};
	}

	\pgfmathsetmacro{\ld}{0.9 * \lz / \f}  %
	\fill[umdgray!40, opacity=0.7]
		(-\lz, 0.5 - \ld) -- (0, 0.35) -- (\f, 1.25) -- (2*\f, 0.9) -- (\f, 1.55) --
		(0, 0.65) -- cycle;

	\fill[beam!30, opacity=0.8]
		(-\lz, 0.5) -- (0, 0.35) -- (\f, 0.35) -- (2*\f, 0) -- (3*\f, -0.35) --
		(4*\f, -0.35) -- (4*\f, -0.65) -- (3*\f, -0.65) -- (2*\f, 0) -- (\f, 0.65) --
		(0, 0.65) -- cycle;
	\fill[beam] (2*\f, 0) circle (2.5pt);

	\fill[umddark] (2*\f-0.08, \a) rectangle (2*\f+0.08, \H);
	\fill[umddark] (2*\f-0.08, -\a) rectangle (2*\f+0.08, -\H);
	\draw[umdred, line width=1.4pt] (2*\f-0.12, 0.78) -- (2*\f+0.12, 1.02)
		(2*\f-0.12, 1.02) -- (2*\f+0.12, 0.78);
	\node[lbl, right] at (2*\f+0.2, 0.9) {$|\mathbf{t}| > f_\text{c}$};
	\draw[{Stealth[length=3pt]}-{Stealth[length=3pt]}, black, line width=0.6pt]
		(2*\f+0.3, 0) -- node[lbl, right] {$f_\text{c}$} (2*\f+0.3, \a);

	\pic[beam, scale=1.5] at (-\lz, 0.5) {laser};
	\pic[umdgray, scale=1.5, rotate=\tilt] at (-\lz, 0.5 - \ld) {laser};

	\fill[beam] (-0.06, 0.35) rectangle (0.06, 0.65);
	\node[lbl, above left, inner sep=1pt] at (-0.04, 0.65) {$\mathbf{p}$};
	\fill[beam] (4*\f-0.06, -0.35) rectangle (4*\f+0.06, -0.65);
	\node[lbl, right] at (4*\f+0.1, -0.5) {$\mathbf{p}$};

	\draw[dir, beam] (0.14 * \f, 0.5) -- (0.67 * \f, 0.5)
		node[midway, below=0.1cm, lbl] {$\boldsymbol{\nu}=\boldsymbol{0}$};
	\draw[dir, umddark!70] (0.33 * \f, 0.8) -- (0.81 * \f, 1.229)
		node[midway, above=0.1cm, sloped, lbl] {$\boldsymbol{\nu}=\mathbf{t}$};

	\node[lbl, below] at (0, -\H) {Sample\strut};
	\node[lbl, below] at (2*\f, -\H) {Pupil plane\strut};
	\node[lbl, below] at (4*\f, -\H) {Sensor\strut};
\end{tikzpicture}%
	\caption{\textbf{Physical interpretation of Gabor atoms.}
		Each Gabor atom can be thought of as a light ray where $\mathbf{p}$ encodes its position in the initial plane and $\boldsymbol{\nu}$ encodes its propagation direction.
		An atom with frequency $\boldsymbol{\nu}=\boldsymbol{0}$ focuses at the center of the pupil plane and is imaged to spatial position $\mathbf{p}$ on the sensor.
		Conversely, an atom with frequency $\boldsymbol{\nu}=\mathbf{t}$ (e.g., a $\boldsymbol{\nu}=\boldsymbol{0}$ atom under illumination with spatial frequency $\mathbf{t}$) focuses off-axis in the pupil plane and is blocked by the pupil stop when $|\mathbf{t}| > f_\text{c}$.
	}
\end{figure}
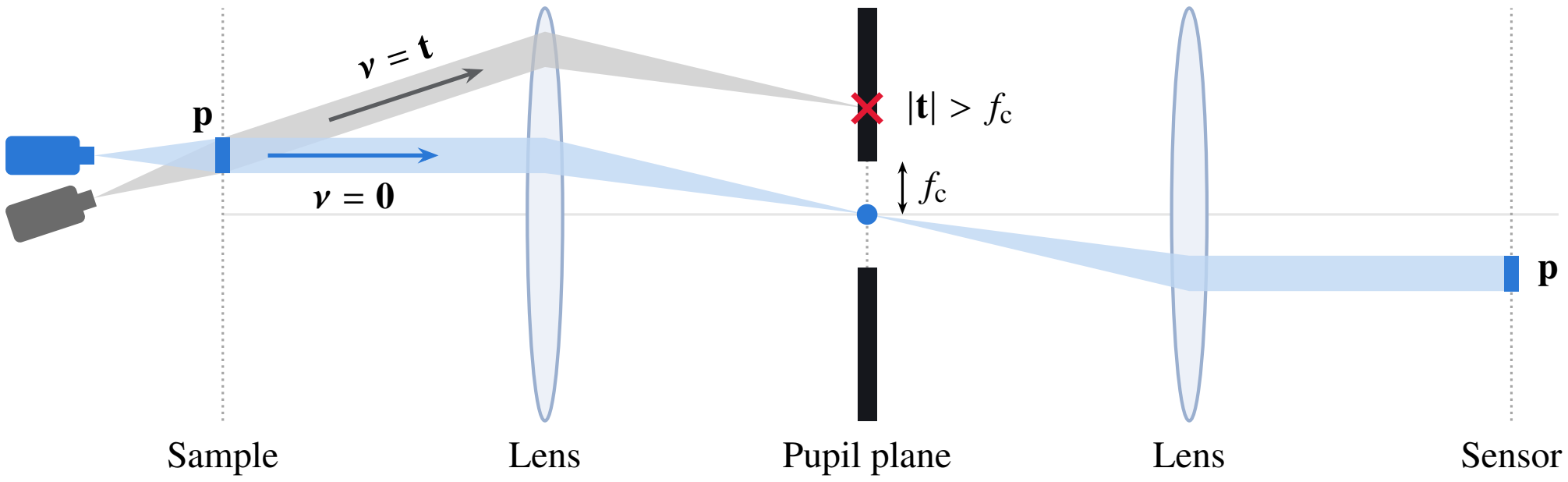

\begin{table}[t]
	\centering
	\caption{\textbf{Parameters used in microscopy experiments.}
		Optical system and Gabor reconstruction parameters used for experiments conducted on real FP microscopy data in Sec.~\ref{sec:reconstructing_real_fpm_data} are listed below.
	}
	\label{tab:microscopy_parameters}
	\setlength{\tabcolsep}{3pt}
	\small
	\newcommand{\stk}[1]{\begin{tabular}[c]{@{}c@{}}#1\end{tabular}}
	\begin{tabular}{|l|c|c|c|c|c|c|c|c|c|c|}
		\hline
		\textbf{Sample} & \stk{$\boldsymbol{HW}$\\\textbf{(px)}} & $\boldsymbol{M}$ & $\boldsymbol{\Delta z}$\,\textbf{($\boldsymbol{\upmu}$m)}
			& $\boldsymbol{\lambda}$\,\textbf{(nm)} & $\boldsymbol{\mathrm{NA}_\mathrm{obj}}$ & \stk{$\boldsymbol{\Delta x}$\\\textbf{($\boldsymbol{\upmu}$m)}}
			& $\boldsymbol{L_x}$ & $\boldsymbol{L_f}$ & \stk{$\boldsymbol{\Delta L_x}$\\\textbf{(px)}} & \stk{$\boldsymbol{\Delta L_f}$\\\textbf{(px)}} \\
		\hline
		Siemens star & $512^2$ & 45 & 16 & 632 & 0.25 & 0.345 & 23 & 33 & 28 & 13.6 \\
		Mouse kidney & $201^2$ & 225 & 25 & 532 & 0.1 & 1.845 & 11 & 71 & 24 & 8.00 \\
		IHC (R/G/B) & $141^2$ & 225 & $-75$/$-35$/$-30$ & 630/532/475 & 0.1 & 1.845 & 8 & 61/71/79 & 24 & 5.61 \\
		Blood smear & $128^2$ & 225 & 0 & 630 & 0.1 & 1.845 & 8 & 65 & 24 & 5.09 \\
		\hline
	\end{tabular}%
\end{table}

\end{document}